\documentclass[11pt,letterpaper]{article}

\usepackage{amsmath,amsthm,nicefrac}
\usepackage{amsfonts,amstext}
\usepackage{bm}
\usepackage{subfigure}
\usepackage{hhline}
\usepackage[table,dvipsnames]{xcolor}
\usepackage{nicefrac}
\usepackage[margin=1in]{geometry}
\usepackage{tikz}
\usepackage{comment}
\usepackage{parskip}
\usepackage{thm-restate}

\usepackage{amssymb}
\usepackage{mathrsfs}
\usepackage{xspace}
\usepackage{soul}
\usepackage{latexsym}
\usepackage{bbm}
\usepackage{enumitem}

\usepackage[pdftex, plainpages = false, pdfpagelabels,
bookmarks=false,
bookmarksopen = true,
bookmarksnumbered = true,
breaklinks = true,
linktocpage,
pagebackref,
colorlinks = true,
allcolors=blue!50!black,
hyperindex = true,
hyperfigures
]{hyperref}
\usepackage{cleveref}
\usepackage{mathtools}

\crefname{table}{table}{tables}
\Crefname{table}{Table}{Tables}
\Crefname{figure}{Figure}{Figures}
\Crefname{algocf}{Algorithm}{Algorithms}
\crefname{algocfline}{line}{lines}
\Crefname{invariant}{Invariant}{Invariants}
\Crefname{claim}{Claim}{Claims}
\Crefname{subclaim}{Subclaim}{Subclaims}

\usepackage{setspace}

\allowdisplaybreaks

\newtheorem{theorem}{Theorem}[section]
\newtheorem{lemma}[theorem]{Lemma}
\newtheorem{claim}[theorem]{Claim}

\newtheorem{corollary}[theorem]{Corollary}

\theoremstyle{definition}
\newtheorem{defn}[theorem]{Definition}

\theoremstyle{remark}

\usepackage[font={small,it}]{caption}

\usepackage[ruled,vlined,noend,linesnumbered]{algorithm2e}

\SetCommentSty{mycommfont}

\newcommand{\EE}{\mathbb{E}}

\newcommand{\II}{\mathbb{I}}

\newcommand{\RR}{\mathbb{R}}

\newcommand{\cB}{\mathcal{B}}
\newcommand{\cC}{\mathcal{C}}
\newcommand{\cD}{\mathcal{D}}

\newcommand{\cF}{\mathcal{F}}
\newcommand{\cG}{\mathcal{G}}

\newcommand{\cI}{\mathcal{I}}

\newcommand{\cM}{\mathcal{M}}

\newcommand{\cO}{\mathcal{O}}
\newcommand{\cP}{\mathcal{P}}

\newcommand{\cS}{\mathcal{S}}
\newcommand{\cT}{\mathcal{T}}

\newcommand{\cW}{\mathcal{W}}

\newcommand{\radius}{\operatorname{rad}}

\newcommand{\wh}{\widehat}

\newcommand{\sse}{\subseteq}
\newcommand{\eps}{\varepsilon}

\newcommand{\nf}{\nicefrac}

\newcommand{\ignore}[1]{}

\newcommand{\initOneLiners}{\setlength{\itemsep}{0pt}
    \setlength{\parsep }{0pt}
    \setlength{\topsep }{0pt}
}

\DeclareMathOperator{\poly}{poly}

\DeclareMathOperator{\cost}{cost}
\DeclareMathOperator{\Ball}{Ball}

\DeclareMathOperator{\OPT}{\mathsf{OPT}}
\DeclareMathOperator{\opt}{\mathsf{opt}}
\DeclareMathOperator{\lo}{\mathsf{lo}}
\DeclareMathOperator{\hi}{\mathsf{hi}}

\DeclareMathOperator{\OPTlambda}{\mathsf{OPT}_\lambda}

\newcommand{\rad}{\operatorname{rad}}
\newcommand{\diam}{\operatorname{diam}}

\renewcommand{\emptyset}{\varnothing}

\newcommand{\MSD}{\textsf{MSD}\xspace}
\newcommand{\MSR}{\textsf{MSR}\xspace}

\newcommand{\sol}{\cS}
\newcommand{\myparagraph}[1]{\textbf{#1}}

\title{A PTAS for the Minimum Sum of Radii Problem}
\date{}

\author{
  Fabrizio Grandoni\thanks{IDSIA, USI-SUPSI. Email: \texttt{fabrizio.grandoni@supsi.ch}. Work supported in part by the SNSF grant 200021-236706.}
  \and
  Anupam Gupta\thanks{Computer Science Department, New York University, and Google Research. Email: \texttt{anupam.g@nyu.edu}. Work supported in part by NSF awards CCF-2422926 and CCF-2608359.}
  \and
  Jatin Yadav\thanks{IIT Delhi. Email: \texttt{jatin.yadav@cse.iitd.ac.in}. Work supported in part by a Google PhD Fellowship.}
}

\begin{document}
\maketitle

\begin{abstract}
  \noindent In the \emph{Minimum Sum of Radii} problem (\MSR) we are given a
  metric space $(P,d)$ with $|P| = n$, and a positive integer $k\in [n]$. Our
  goal is to partition $P$ into $k$ subsets (the \emph{clusters}) so
  as to minimize the sum of the radii of these clusters. This problem
  admits a quasi-polynomial-time approximation scheme [Gibson et
  al.-SWAT08] and a parametrized approximation scheme [Grandoni et
  al.-FOCS26]. The current-best approximation factor achievable in
  polynomial time is $3+\eps$ for an arbitrary constant $\eps>0$
  [Buchem et al.-SODA24].

  A major and long-standing open problem in the area is whether the
  problem admits a polynomial-time approximation scheme (PTAS), i.e.,
  can one get an algorithm that, given any $\eps > 0$, returns a
  $(1+\eps)$-approximation in time $\poly_\eps(n)$. We answer this
  question in the affirmative. Our result is based on two main
  ingredients: (i)~a Lagrangian-multiplier preserving approximation
  scheme for a facility location variant of \MSR, and (ii)~a black-box
  $(1+\eps)$-approximate bipoint rounding algorithm. Both ingredients
  involve substantially novel ideas.

  Using a standard reduction, this implies a polynomial-time $2+\eps$
  approximation for the related \emph{Minimum Sum of Diameters} problem
  (\MSD), where the goal is to minimize the sum of the diameters of
  the clusters, rather than the sum of their radii. This improves on
  the previous best $4+\eps$ approximation [Eube and R\"oglin-ESA26], and
  is essentially best possible, since getting an approximation factor
  better than $2$ is not possible unless $P=NP$ [Doddi et al.-SWAT00].
\end{abstract}

\section{Introduction}

We consider the classical \emph{Minimum Sum of Radii} problem (\MSR). Here we
are given a (symmetric) metric space $\cM = (P,d)$, with $P$ being a
collection of $n$ \emph{points}. Given an integer $k\in [n]$ denoting
the target number of clusters, a feasible solution $\sol$
is any
partition of the point set $P$ into at most $k$ subsets, which
are
called \emph{clusters}. The \emph{radius} of a cluster $C \sse P$ is
defined as
$\radius(C):=\min_{p \in P} \max_{q \in C} d(p,q)$.The objective function, that we
wish to minimize, is the sum of the radii of the clusters in
$\sol$. It is sometimes convenient to represent a solution $\sol$ as a
collection $\{B_1,\ldots,B_k\}$ of \emph{balls}, where the ball
$B_i=\Ball(p_i,r_i)$ is centered at some point $p_i$ and has radius
$r_i \in \RR_{\geq 0}$. Ball $B_i$ can cover all the points at distance at
most $r_i$ from $p_i$ (at cost $r_i$), and hence a point may belong to
several balls; we only require that the balls together cover all the
points in $P$.

This problem is NP-hard~\cite{GKKPV08}, and hence has been studied in
terms of approximation algorithms. Charikar and
Panigrahy~\cite{CP01,CP04} obtained the first polynomial-time
constant-approximation algorithm for this problem; they gave a
$3.504+\eps$ approximation for every constant $\eps>0$. The
approximation ratio was improved to $3.389$ by Friggstad and
Jamshidian~\cite{FJ22}, and finally to $3+\eps$ by Buchem, Ettmayr,
Rosado, and Wiese~\cite{BERW24}. Using a very different set of
techniques, Gibson, Kanade, Krohn, Pirwani, and
Varadarajan~\cite{GKKPV08} presented a QPTAS for \MSR, i.e., a scheme
to get a $(1+\eps)$-approximation that runs in quasi-polynomial time for
any fixed constant $\eps>0$. This makes the existence of a PTAS for
the problem very likely. Recently, Grandoni, Gupta and
Yadav~\cite{GGY26} presented an FPT approximation scheme for this
problem parameterized by $k$. More precisely, they show how to
compute, for any $\eps>0$, a $1+\eps$ approximation in time
$f(\eps,k)\,n^{\poly(1/\eps)}$ for some function $f$ of $\eps$ and $k$.

We also consider the related \emph{Minimum Sum of Diameters} problem
(\MSD). While the input and the output is the same as in \MSR, the
objective function to be minimized is now the sum of the
\emph{diameters} of the clusters. We recall that the \emph{diameter}
of a subset of points $C\subseteq P$ is
$\diam(C):=\max_{u,v\in C}d(u,v)$. A simple reduction implies that an
$\alpha$-approximation for \MSR implies a $2\alpha$-approximation for
\MSD. The current-best polynomial-time approximation factor for \MSD is $(4+\eps)$~\cite{EubeR26}. One can also obtain a
$(2+\eps)$-approximation in quasi-polynomial
time~\cite{GKKPV08}. Moreover, \MSD is NP-hard to approximate by a
factor strictly below $2$~\cite{DMRTW00}. Grandoni et al.~\cite{GGY26}
present an FPT approximation scheme for this problem parameterized by
$k$.

\subsection{Our Results and Techniques}

In this paper we address a long-standing open problem in this area,
and give a PTAS for the minimum sum of radii problem:
\begin{theorem}
  \label{thm:PTAS}
  There is a randomized algorithm for the minimum sum of radii (\MSR)
  which, given any $\eps \in (0,\nf1{10})$, produces a
  $(1+\eps)$-approximation in time $n^{2^{O(1/\eps)}}$ with high
  probability.
\end{theorem}
As an immediate consequence we also obtain:
\begin{corollary}
  \label{thm:MSD-mainx}
  For any constant $\eps \in (0,\nf1{10})$, there is a polynomial-time
  randomized $2+\eps$-approximation for \MSD.
\end{corollary}
We remark that the result for \MSD is almost the best possible, since
a strictly-better-than-$2$ approximation would imply $P=NP$, due to
the hardness-of-approximation results of~\cite{DMRTW00}.

Our PTAS for \MSR is based on two main ingredients: (1) a
Lagrangian-Multiplier Preserving (LMP) approximation scheme for a
natural facility location variant of \MSR; (2) a
$(1+\eps)$-approximate bipoint rounding algorithm. We next sketch how
these two results are obtained.

\subsubsection{An LMP Approximation Scheme}

We begin by considering a facility location variant of \MSR, where
again we must cover all the points, but there is no bound $k$ on the
number of clusters in the solution; instead, we pay a fixed cost
$\lambda$ for each new cluster that we open. One key idea that we
exploit is as follows: since a simple greedy algorithm provides a
$3$-approximation for this problem w.r.t.\ the value of a natural LP
relaxation, we can guarantee that some balls cannot belong to the
optimal solution. Indeed, for ball $B=\Ball(c_B,r_B)$ covering points
$X \subseteq P$, if the optimal LP solution value for covering $X$ is
strictly less than $(r_B + \lambda)/3$, we have a certificate that $B$
\emph{does not} belong to any optimal solution. This allows us to
focus on the remaining balls; we call these \emph{certified}, and use
their properties critically in our analysis.

The first step of our algorithm is to construct a hierarchical
partition of the point set $P$. Roughly speaking, we partition the
range of possible radii by cutting them at points
$a_1,\ldots,a_{t-1}$, where $a_\ell=a_{\ell-1} \cdot 2^L$ for a
sufficiently large constant $L=O_\eps(1)$.
The radius of any optimal ball $B$ is either $a_0 = 0$, or it is contained
in some interval $(a_{\ell-1},a_{\ell}]$ (in which case we say that
$B$ is a level-$\ell$ ball). We choose $a_1=\Theta_\eps(\lambda)$
randomly from a suitable set so that, intuitively, the radius $r_B$ of
any $\ell$-level optimal ball $B$ is most likely ``much larger'' than
$a_{\ell-1}$ and ``much smaller'' than $a_\ell$.

Next, we build recursively a hierarchical partition of the points,
starting with $X=P$ at level $t$, as follows. In each node of the
recursion we are given a level $\ell$ and a subset of points
$X$. First, we build an $R_1$-net $N$ with radius parameter
$R_1=\Theta(a_\ell)$ for the points in $X$; recall that the points in
$N\subseteq X$ have pairwise distance more than $R_1$, and any other
certified point in $X$ is at distance at most $R_1$ from some point in
$N$. (We actually build the net only for points covered by certified
balls with radii in $(a_{\ell-1}, a_\ell]$, but one can ignore this at
  the first reading.)
Then we use the net $N$ to build a low-diameter decomposition of
the points $X$: we pick a random radius $R_2>R_1$ with
$R_2=\Theta(a_\ell)$. Then for each net point $p\in N$, we create a
(\emph{near}) part in the partition by ``capturing'' all points in $X$
at distance at most $R_2$ from $p$ which were not previously
captured. Some points in $X$ might not be captured: we create a final
\emph{far} part containing them. Each set obtained in this way forms a
descendant node in the recursion of level $\ell-1$: we stop at level
$0$.

This partition is then used within an approach based on dynamic
programming (DP). Each DP entry is indexed by a set $X$ of points
taken from the above-described partition at level $\ell$, plus a
collection of $O_\eps(1)$-many certified balls $\cI$ of radius
strictly larger than $a_\ell$. For simplicity, let us focus on
$\ell\geq 2$: here, speaking intuitively (and slightly imprecisely),
$\cI$ are optimal balls intersecting with $X$ of level larger than
$\ell$. (The $\ell = 1$ case is analogous but presents additional technical issues.)

Consider the refinement $X_1,\ldots,X_q,X_{far}$ of $X$ of level
$\ell-1$ in the above partition, where $X_{far}$ is the far part. We
make a special recursive call for $X_{far}$, passing the subset of
$\cI$ that (roughly speaking) intersects $X_{far}$. Next, we consider
any other part $X_j$ for $j\in [q]$; recall that part $X_j$ has radius
at most $R_2=O(a_\ell)$ by construction. If expanding the radius of
some ball $B\in \cI$ by a carefully chosen $O(a_\ell)$ amount covers
the entire $X_j$, we simply discard the part $X_j$---the intuition is
that we will include slightly expanded version of the balls in $\cI$
in the final solution (and this would cover $X_j$). Moreover, this
expansion of balls in $\cI$ would only increase the cost by a
$1+O(\eps)$-factor in expectation.

We now focus on the remaining sets $X_j$ which are far from balls in
$\cI$. Na\"{\i}vely, for each such $X_j$ we would like to guess the
level-$\ell$ optimal balls $\cI(X_j)$ intersecting $X_j$, so that we
can use the corresponding precomputed solution in the DP table and
complete the inductive step. This approach has a major issue: the same
optimal ball $B$ at level $\ell$ can intersect multiple sets $X_j$,
causing us to pay the radius $r_B$ of $B$ multiple times in the DP
cost. In particular, this can happen $\Theta(1)$ times in expectation,
which would ruin our chances of getting a PTAS. (Technically, there is
another issue: we suffer an additional cost related to optimal balls
of level lower than $\ell$, but that part turns out to be less of a
problem.)

Therefore, we use a different approach. We create an auxiliary
unweighted graph whose nodes are the sets $X_j$ and which has an edge
between two such sets if they are at distance at most some other
distance $R_3=\Theta(a_\ell)$. Now consider an optimal ball $B$ at level
$\ell$, and the sets $X_j$ that it intersects: the latter sets must
form a clique in the auxiliary graph. Using the properties of
certified balls, we now argue that such a clique has expected size
$O(\frac{a_\ell}{a_{\ell-1}})=O(2^L)$, which we use crucially in our
analysis. Next, we partition the nodes of the auxiliary graph into
\emph{groups} $G_1,\ldots,G_g$ using the randomized partitioning
routine by C\u{a}linescu et al.~\cite{CKR04}, by setting the random
hop-distance to some large enough value $R_4=O_\eps(1)$. The idea is
then to make coordinated guesses about level-$\ell$ optimal balls $\cI(G_h)$ which intersect the sets $X_j\in G_h$ within each group. Since the union of the sets in any group has radius at most $O(R_4 \cdot R_3) = O_\eps(1) \cdot a_\ell$, the number of level-$\ell$ optimal balls intersecting each group is $O_{\eps}(1)$.
The rest of the algorithm remains unchanged. In particular, in the
subproblem corresponding to $X_j$, we still consider only the part of
$\cI(G_h)$ intersecting $X_j$. To see what we gain by doing this: note
that now a ball $B$ of level $\ell$ intersects only
$1+O(\eps)$ groups in expectation. This uses the fact that the cliques
that we mentioned earlier have size $O(2^L)$, plus the property of the
randomized partitioning routine of \cite{CKR04}.  In this way, the
extra cost due to multiple cuts of the same optimal ball only adds
$O(\eps)$ to the expected approximation factor.

We emphasize that the idea of performing dynamic programming over
hierarchical partitions while exploiting the local sparsity of the optimal solution also
appears in~\cite{BBGH24}, building on the recursive partitioning approach of~\cite{GKKPV08}; however, they do this for the original \MSR problem, whereas we perform this for the Lagrangian, which allows us to duplicate (a small number of) optimal balls. Moreover, their partitions are solution-independent decompositions of the metric, whereas we build the hierarchical partition around certified balls, an LP-based proxy for the optimal balls; this helps us bound the amount of computation at each node of the DP.

\subsubsection{A Bipoint Rounding Algorithm}

Given the above LMP approximation scheme, we build a so-called
\emph{bipoint solution}. In more detail, let $\sol(\lambda)$
be the solution
produced by the LMP algorithm with facility cost $\lambda$. Performing
a search over a fine polynomial-size grid of $\lambda$ values (or via binary search), we can find two values $\lambda_1$ and
$\lambda_2<\lambda_1$ that are very close, such that
$k_1=|\sol(\lambda_1)|\leq k <k_2=|\sol(\lambda_2)|$. Let
$\theta\in [0,1]$ be such that $\theta k_1+(1-\theta) k_2 = k$, i.e.,
$\theta=\frac{k_2-k}{k_2-k_1}$. A bipoint solution $\sol_{bp}$ can be
interpreted as a convex combination of $\sol_1:=\sol(\lambda_1)$ and $\sol_2:=\sol(\lambda_2)$ where
$\sol_1$ is taken by an amount of $\theta$. In particular $\sol_{bp}$
opens $k$ clusters in a fractional sense. We naturally define
$$
\cost(\sol_{bp}):=\theta \cost(\sol_1)+(1-\theta) \cost(\sol_2).
$$
By imposing $\lambda_1-\lambda_2$ small enough, we can guarantee that
$\cost(\sol_{bp})\leq (1+\eps)\opt$, where $\opt$ is the optimal cost
of the input \MSR instance.

At a high level, the goal of our bipoint rounding algorithm is to
transform $\sol_{bp}$ into a single feasible solution of cost at most
$(1+O(\eps))\,\cost(\sol_{bp})$. More precisely, by performing an
initial guessing of the $O_\eps(1)$ largest balls in $\OPT$ (and running the LMP algorithm on the remaining uncovered points $X$), and exploiting the
specific features of the LMP approximation scheme, we can also
guarantee the following extra property: both the solutions
$\sol_1, \sol_2$ consist only of balls of radius at most
$R = O(\eps^4 \opt)$. Hence it is sufficient to obtain a solution of cost at
most $(1+O(\eps))\cost(\sol_{bp})+ O(R/\eps^3)$.

\myparagraph{Some Easy Cases.} The rounding is easy to do in some special cases. For example, if
$\cost(\sol_1)\leq \cost(\sol_2)$, we can simply return $\sol_1$
having $k_1 \leq k$ clusters, whose cost is at most
$\cost(\sol_{bp})$. We can return $\sol_1$ also when
$(1-\theta)\leq \eps$, since in that case
$\cost(\sol_1)\leq \frac{1}{1-\eps}\cost(\sol_{bp})$.

\myparagraph{The Case of Small $\theta$.} The case $\theta\leq \eps$ is
already slightly non-trivial. In this case, the idea is to assign each
ball of $\sol_2$ to some ball of $\sol_1=\{B_1,\ldots,B_{k_1}\}$ that
it intersects, breaking ties arbitrarily. For a ball
$B_i = \Ball(c_i,r_i)$, let $s_i$ be the number of balls
of $\sol_2$ assigned to it, and let $\hat{r}_i$ be the maximum radius
of any such ball (where we set $\hat{r}_i = 0$ if $B_i$ is assigned no
ball). One way to obtain a feasible solution is to start from
$\sol'=\sol_2$, and then iteratively replace the balls assigned to
some $B_i$ with the expanded ball
$B'_i:=\Ball(c_i,r_i+2\hat{r}_i)$. Notice that this
reduces $|\sol'|$ by $s_i-1$, and increases the cost of the solution
$\sol'$ by at most $r_i+\hat{r}_i$. To get a feasible solution, the
sum of $(s_i-1)$ over the selected $B_i$ must be at least $k_2-k$, and
we wish to minimize the total increase of the cost w.r.t.\
$\sol_2$. We can choose a convenient set of balls by defining a
knapsack-style LP with a single covering constraint and an optimal
fractional value at most $\theta(\cost(\sol_1)+\cost(\sol_2))$. An
optimal basic solution has at most one fractional variable; we round
this up to $1$ (if $s_i \geq 1$). The latter rounding introduces an additional cost at
most $2R$ more than the optimal fractional cost, giving us a solution
of cost at most
$\theta\cost(\sol_1)+ (1+\theta) \cost(\sol_2)+2R\leq
(1+O(\eps))\cost(\sol_{bp})+O(R)$, completing the proof when
$\theta \leq \eps$.

\myparagraph{The Case $\theta \in [\eps,1-\eps]$.} The remaining case is the heart of the argument, and the most
interesting one. Recall that we have $\theta \in [\eps, 1-\eps]$ and
$\cost(\sol_1)>\cost(\sol_2)$.  Intuitively, our goal is to open at
most the target number $\theta|\sol_1|+(1-\theta)|\sol_2|$ of
clusters, and pay (roughly) at most the target cost
$\cost(\sol_{bp})$. We start by performing \emph{local improvement}
steps as follows. Consider an arbitrary ball $B =\Ball(c_B, r_B)$ centered at an uncovered point $c_B \in X$ of radius
$r_B$: let $\sol_i(B)$ be the balls of $\sol_i$ that \emph{intersect} $B$ for each $i \in \{1,2\}$, and let
$\cost(\sol_i(B))$ denote the total radius of these
balls.
Now whenever $r_B + 2R \leq \theta\cost(\sol_1(B))+(1-\theta) \cost(\sol_2(B))$, we
add the expanded ball $B' = \Ball(c_B, r_B + 2R)$ (which covers all balls in $\sol_1(B) \cup \sol_2(B)$) to the solution under construction, remove $\sol_i(B)$ from
$\sol_i$, and remove the points covered by $B'$ from the points that
need to be covered. Notice that since $c_B \in X$ must be covered by both $\sol_1$ and $\sol_2$, it must be the case that both $\sol_1(B)$ and $\sol_2(B)$
are non-empty. Thus by adding one ball $B'$ to our solution we decrease
the target number of clusters by
$\theta|\sol_1(B)|+(1-\theta)|\sol_2(B)|\geq 1$. Furthermore, the
decrease of the target cost
$\theta\cost(\sol_1)+(1-\theta)\cost(\sol_2)$ is lower bounded by
the cost $r_B + 2R$ of $B'$. Intuitively, if we could perform these
steps till all points are covered, our goal would be accomplished
trivially.

\myparagraph{The Intersection Graph.} Overloading notation, let $\sol_1$ and $\sol_2$ be the solutions after
the local improvement steps, so that no ball $B$ with a local
improvement step exists. Let us next interpret $\sol_1$ and $\sol_2$
as clusters (rather than balls), where we break ties arbitrarily. We
construct a bipartite graph that has the clusters of $\sol_1$ on the
left and $\sol_2$ on the right side, and an edge between two clusters
precisely when they share at least one point. Consider the connected
components $G_1,\ldots,G_q$ of this intersection graph, and denote by
$\sol_i(G_j)$ the set of clusters of $\sol_i$ contained in
$G_j$. Intuitively, from each $G_j$, we would like to retain either
the clusters of $\sol_1(G_j)$ or the ones of $\sol_2(G_j)$. Our goal
is to compute a \emph{cheap} solution (w.r.t.\ the target cost
$\cost'=\theta\cost(\sol_1)+(1-\theta)\cost(\sol_2)$), and at the same
time to open at most the target number
$k'=\theta |\sol_1|+(1-\theta) |\sol_2|$ of clusters. Based on this,
we can define another Knapsack-style LP with a variable $x_j$ for each
$G_j$, where we interpret $x_j=1$ (resp., $x_j = 0$) as the choice of
including $\sol_1(G_j)$ (resp., $\sol_2(G_j)$) in our solution. We
wish to minimize
$\cost(\sol_2)+\sum_{j}x_j(\cost(\sol_1(G_j))-\cost(\sol_2(G_j)))$. The
sole constraint says that we can open at most $k'$ clusters, i.e.,
$k_2+\sum_{j}x_j(|\sol_1(G_j)|-|\sol_2(G_j)|)\leq k'$. Setting
all $x_j \gets \theta$ gives a feasible fractional solution with the
target cost $\cost'$. Again, an optimal basic solution $x^*$ has at
most one fractional variable $x^*_j$, allowing us to fix the choices
for all but a single component, and focus our attention on the sole
remaining \emph{fractional} connected component $G_j$.

\myparagraph{The Case of the Last Cluster.}  To handle this connected
component in the intersection graph, let
$w_j=\cost(\sol_1(G_j))+\cost(\sol_2(G_j))$ be the total radii of the
clusters $\sol_1(G_j)\cup \sol_2(G_j)$. If $w_j\leq R/\eps^2$, we can
just add to our final solution the solution $\sol_i(G_j)$ of minimum
cardinality (this guarantees that the target number of clusters is not
exceeded overall). Otherwise, we choose a random uniform value
$D'\in [D,2D]$, where $D=\Theta(\eps w_j)$, and an arbitrary point $x$
to be covered. We consider the ball $B=\Ball(x,D')$. It turns out that
(deterministically, since no local improvement exists and $G_j$ is
connected) the balls in $\sol_1(G_j)\cup \sol_2(G_j)$ that are fully
contained in $B$ (resp., fully disjoint from $B$) have total radius at
most $(1-O(\eps))w_j$. Let ${\mathcal B}_i$ be the (\emph{boundary})
balls in $\sol_i(G_j)$ that intersect $B$ without being contained in
it. It turns out that the expected cardinality of ${\mathcal B}_i$ is
$O(1/\eps)$ (hence the respective expected cost is
$O(R/\eps)$). Therefore, it is not hard to cover (at low cost) all the
points in the boundary balls with at most
$\theta|{\mathcal B}_1|+(1-\theta)|{\mathcal B}_2|$ many balls:
roughly speaking, after adding one neighbor in $G_j$ for any isolated
boundary ball so that every connected component of
${\mathcal B}_1 \cup {\mathcal B}_2$ contains at least one ball from
each of $\sol_1(G_j)$ and $\sol_2(G_j)$, we replace each connected
component of ${\mathcal B}_1 \cup {\mathcal B}_2$ by a single ball of
radius equal to twice the sum of radii in that component (which covers
the entire component, uses at most
$\min(|{\mathcal B}_1|, |{\mathcal B}_2|) \leq \theta|{\mathcal B}_1|
+ (1-\theta)|{\mathcal B}_2|$ balls in total, and costs
$O(R/\eps)$).
This way, we obtain a subproblem with the boundary balls removed. To
this subproblem, we apply again the Knapsack-style argument from
before to identify a new single fractional component $G'$. The
critical observation is now that, by construction, the balls of $G'$
are either all fully contained in $B$, or all fully disjoint from
$B$. In both cases, by the previous property, the total cost $w'$ of
the balls of $G'$ is at most $(1-O(\eps))w_j$. Intuitively, we made
progress by obtaining a fractional component of \emph{substantially}
lower cost. To this component we apply the same approach recursively.

\subsection{Other Related Work}
\label{sec:related-work}

Gibson et al.~\cite{GKKPV08} showed that the \MSR problem can be
solved exactly in $n^{O(\log n \log \Delta)}$ time, where $\Delta$ is
the aspect ratio of the metric space. The running time was recently
improved to $n^{O(\log n \log\log n + \log \Delta)}$ by Banerjee,
Bartal, Gottlieb, and Hovav~\cite{BBGH24}. In another work, Gibson et
al.~\cite{GKKPV12} showed that \MSR can be solved in polynomial time
for Euclidean spaces of fixed dimension. While there is a trivial
polynomial time exact algorithm for \MSR when $k$ is a constant (one
can choose the centers and the radii of all the clusters in $n^{O(k)}$
time), an exact polynomial time algorithm for \MSD for a constant $k$
was first given by Behsaz and Salavatipour~\cite{behsaz-savalatipour},
with a runtime of $n^{O(k^2)}$. The running time was then improved to
$n^{5k + O(1)}$
by Banerjee et al.~\cite{BBGH25}, and later to $n^{k+O(1)}$ by
Grandoni, Gupta, and Yadav \cite{GGY26}.

\MSR and \MSD belong to a well-studied family of $k$-clustering problems, where we are given a collection of $n$ elements, the clients, in a metric space, and a feasible solution is a partition of them into $k$ subsets, the clusters. Different problems then use different objective functions. Among the best-studied such problems, let us mention $k$-Median \cite{CCGG98,JV01,CGTS02,JMMSV03,AGKMMP04,CL12,LS16,BPRST17,ANSW20,CEMN22,GPST23,CFLS23,CGLSS25stoc}, $k$-Means \cite{KMNPSW02,GT08,FRS16focs,CKM16focs,C18soda,ANSW20,GORSV22,CEMN22,CCGGLW25,CCGGLW26,BGHLWW26focs,ACCGGLW27} and Min-Sum $k$-Clustering \cite{BCR01,VKKR03,CS10,BFSS19,BOR21,NRS24}.

\section{Preliminaries and notation}
\label{sec:preliminaries}

For any point set $X \subseteq P$, its \emph{radius} is $\rad(X) = \min_{p \in P} \max_{q \in X} d(p, q)$ and its \emph{diameter} is $\diam(X) = \max_{p, q \in X} d(p, q)$. We write $\Ball(x, r) = \{p \in P: d(x, p) \le r\}$ for the \emph{ball} of radius $r$ centered at $x$, and let $\cB = \{\Ball(p, d(p, q)): p, q \in P\}$ be the set of all the minimal balls. For a ball $B$, we denote its center by $c^{}_B$ and its radius by $r^{}_B$. A set of balls $\cC$ \emph{covers} a point $x$ if $x \in \bigcup_{C \in \cC} C$. For a set of balls $\cS \subseteq \cB$, we write $\cost(\cS) = \sum_{B \in \cS} r^{}_B$ for its sum of radii. Our goal is to find a set $\sol$ of at most $k$ balls that covers $P$, minimizing $\cost(\sol)$. We denote an optimal solution by $\OPT$ and its cost by $\opt = \cost(\OPT)$.

In the \emph{Lagrangian relaxation} of the problem, we are given an opening cost $\lambda \geq 0$ and seek a set of balls $\cS$ covering $P$ that minimizes $\cost^{}_\lambda(\cS) = \cost(\cS) + \lambda |\cS|$, with no restriction on $|\cS|$. We denote an optimal solution by $\OPTlambda$ and its total cost by $\opt_\lambda = \cost_\lambda(\OPT_\lambda)$.

Throughout the paper, we assume the error parameter $\eps$ to be in $(0, \nf1{10})$. We use the following preprocessing lemma from~\cite{GGY26} to assume that all distances are integers and the optimum solution has cost at most $\frac{8k}{\eps}$.
\begin{lemma}[Preprocessing]
  \label{lem:reduction:radii}
  Let $\eps\in (0,\nf1{10})$. Given a $(1+\eps)$-approximation algorithm with running time $T(n,k,\eps)$ for instances of \MSR where all the distances are positive integers in the range $[1, \lceil \frac{10k}{\eps}\rceil]$, and the optimum solution has cost at most $\frac{8k}{\eps}$, there exists a $(1+\eps)^2$ approximation algorithm for general instances of \MSR with running time $T(n,k,\eps)+ n^{O(1)}$.
\end{lemma}

The lemma in~\cite{GGY26} includes an upper bound of $8k/\eps$ on the optimal cost but does not explicitly impose an upper bound on individual pairwise distances. We justify this additional assumption  here. Since there exists a solution with cost $\le \frac{8k}{\eps}$, no ball of radius $> \frac{9k}{\eps}$ can be used in a $(1+\eta)$ approximate solution for any $0 \le \eta < \tfrac{1}{10}$. Thus, we can apply $d(u, v) = \min(d(u, v), \lceil\frac{10k}{\eps}\rceil)$ to all pairs $(u, v)$ of points while preserving the $(1+\eps)$ approximate solutions (Any $(1+\eps)$ approximation before the distance ceiling step remains a $(1+\eps)$ approximation after the distance ceiling step and vice versa, for each $0 < \eps < \nicefrac{1}{10}$). This
modification also maintains that the new distances are integers satisfying the triangle inequality.

\section{The Lagrangian Relaxation and Certified Balls}
\label{sec:LP-LMP}

In the \emph{Lagrangian relaxation} of the min-sum radii problem, we
are given an opening cost $\lambda \geq 0$, and want to find a set
$\sol$ of balls that minimizes
$\cost^{}_\lambda(\sol) =\cost(\sol) + \lambda |\sol|$, with no
restriction on $|\sol|$. Formally, fix a set $X \subseteq P$ of points
to be covered, and consider the following linear programming relaxation.  There is a
variable $x_B$ for every potential ball $B \in \cB$; thus, balls whose
centers lie in $P \setminus X$ may also be selected, and we want to
(fractionally) select balls to cover all of $X$, where we pay
$\lambda$ plus the radius $r_B$ per selected ball $B$.
\begin{equation}
\tag{Lagrangian-LP}
\label{eqn:unrestricted_lp}
\begin{aligned}
\min \quad & \sum_{B \in \cB} (r^{}_B + \lambda)x^{}_B \\
\text{subject to}\quad
& \sum_{B \in \cB:\, p \in B} x^{}_B \geq 1 && \text{for every } p \in X,\\
& x_B \geq 0 && \text{for every } B \in \cB.
\end{aligned}
\end{equation}
Then the set of balls corresponding to an optimal integer solution to this problem will be denoted by $\OPTlambda(X)$; let $\opt_\lambda(X) = \cost_\lambda(\OPT_\lambda(X))$ denote its total cost.

Its (packing) dual program has a variable $y_p$ for every point
$p \in X$:
\[
\begin{aligned}
\max \quad & \sum_{p \in X} y_p \\
\text{subject to}\quad
& \sum_{p \in X \cap B} y_p \leq r^{}_B + \lambda && \text{for every } B \in \cB,\\
& y_p \geq 0 && \text{for every } p \in X.
\end{aligned}
\]

Let $\opt_{f,\lambda}(X)$ denote the optimal value of the above linear
program.  Consider the
following rounding algorithm: solve the LP to get an optimal pair
$(x,y)$ of primal and dual solutions; initialize $\sol$ to be
the empty set. Process balls $B \in \cB$ with $x_B > 0$ in
\emph{decreasing} order of radii. For each such ball $B$, add it to
$\sol$ if it does not intersect any previously selected ball. Finally,
return the set $\sol' = \{\Ball(c^{}_B, 3r^{}_B) : B \in \sol\}$ obtained by tripling the radius of each ball in $\sol$.
\begin{lemma}
\label{lem:3-approx-lp}
  For any $X \subseteq P$, the above greedy rounding algorithm outputs a set $\sol'$ of balls covering $X$ with $\cost_\lambda(\sol') \leq 3\,\opt_{f,\lambda}(X)$.
\end{lemma}

\begin{proof}
  Observe that $\sol'$ covers all the points in $X$. Indeed, any
  point $x \in X$ must belong to some ball $B$ with $x_B > 0$. If $B$
  is not selected, then $B$ intersects some previously selected ball
  $B'$ (of radius at least as large as that of $B$), and therefore
  $d(x, c^{}_{B'}) \leq r^{}_{B'} + 2r^{}_B \leq 3r^{}_{B'}$. Also, by
  complementary slackness, each ball $B$ with $x_B > 0$ satisfies
  $\sum_{p \in X \cap B} y_p = r_B + \lambda$. Therefore, the total
  cost of the selected balls is at most:
  \[\cost_\lambda(\sol') \leq \sum_{B \in \sol} (3 r^{}_B + \lambda) \leq 3\sum_{B \in \sol}
    (r^{}_B + \lambda) = 3 \sum_{B \in \sol} \sum_{p \in X \cap B} y_p
    \leq 3\,\sum_{p \in X} y_p = 3\,\opt_{f,\lambda}(X),\]
  where the last inequality follows from the fact that no two balls in
  $\sol$ intersect.
\end{proof}

Consider a set $P'\subseteq P$ of points to be covered. The following claim serves as a sufficient condition for ruling out a
ball from the optimal solution $\OPTlambda(P')$.
\begin{claim}
  \label{clm:candidate_test}
  For any $B \in \cB$, if $\opt_{f,\lambda}(B \cap P') < \frac{r^{}_B + \lambda}{3}$,
  then $B \notin \OPTlambda(P')$.
\end{claim}
\begin{proof}
  Suppose $B \in \OPTlambda(P')$. Then, replacing $B$ by the set of balls
  obtained by the above procedure applied to $X = B \cap P'$ saves at least
  $r^{}_B + \lambda - 3 \opt_{f,\lambda}(B \cap P') > 0$, contradicting the optimality
  of $\OPTlambda(P')$.
\end{proof}

Henceforth, let
$\cC(P') = \{B \in \cB: \opt_{f,\lambda}(B\cap P') \geq \frac{r^{}_B +
  \lambda}{3}\}$ be the set of ``certified balls'' that are not ruled
out by this test; by \Cref{clm:candidate_test}, we are guaranteed that $\OPTlambda(P') \subseteq \cC(P')$. Restricting attention to certified balls is crucial in the next section: when constructing the level-$i$ partition, we only place net points inside certified balls of radius in $(a_{i-1}, a_i]$. Since each such certified ball $C$ satisfies $\opt_{f,\lambda}(C \cap P') \geq (a_{i-1}+\lambda)/3$, any set of optimal balls covering $C \cap P'$ must pay at least $(a_{i-1}+\lambda)/3$. Because the certified balls around distinct net points are pairwise far apart, a packing argument bounds the number of relevant net points (and hence partition pieces) near any point in $P$ (\Cref{lem:num_close_net_points_small}).

\section{The LMP Approximation Scheme}
\label{sec:lmp-appr-scheme}

In the next few sections, we prove the following theorem:

\begin{restatable}[LMP approximation scheme]{theorem}{LMPScheme}
\label{thm:lmp_scheme}
For any $\eps > 0$, there exists a randomized algorithm with runtime $n^{2^{O(1/\eps)}}$, that, given any $\lambda \in [\frac{\eps}{k}, \frac{10k}{\eps}]$ and $P' \subseteq P$, outputs a set $\cS$ of balls that cover $P'$, satisfying
\[\frac{\cost(\cS)}{1 + \eps} + \lambda |\cS| \leq \cost_{\lambda}(\OPTlambda(P'))\]
with probability at least $1 - \frac{\eps^2}{n^4}$.
\end{restatable}

We refer to $P'$ as the client set. Throughout the section, an \emph{optimal ball} refers to a ball from $\OPTlambda(P')$. If $P' = \emptyset$ we return $\emptyset$. We assume $\lambda > 0$, else there is a trivial optimal solution that
opens a ball of radius $0$ at each point $p \in P'$. The algorithm
consists of two \emph{phases}; the first phase creates a hierarchical
partition of the point set $P'$, and the second phase performs dynamic
programming on the created hierarchical partition. Before we give the
details of these phases, we describe two frequently used subroutines:

\begin{itemize}
\item \textbf{Net Finding:} \textsc{Net}$(X, r)$ outputs a $r$-net for the set
  $X \subseteq P$. Recall that an \emph{$r$-net} of $X$ is a subset
  $N$ of $X$, such that any two points in $N$ are more than $r$ apart
  (the ``packing'' property), and any point in $X$ has distance
  $\leq r$ to at least one point in $N$ (the ``covering''
  property). The algorithm starts with $N \gets \emptyset$;
  while there exists some point in $X$ not within distance $r$ of
  the current $N$, it adds one such point.

\item \textbf{(Partial) Low-Diameter Decomposition:}
  \textsc{LDD}$(X, Y, a, b)$ takes two sets $X, Y \sse P$, and creates
  a partition of $X$ as follows: it first chooses a uniformly random
  radius $\ell \in [a, b]$. Then for each point $y \in Y$ in a
  \emph{fixed but arbitrary order}, it creates a part $P_y \sse X$
  consisting of all points in $X$ at distance $\leq \ell$ from $y$,
  and removes those points from further consideration. In case the
  union of $\{P_y \mid y \in Y\}$ does not cover all of $X$, all the
  remaining points in $X$ form the ``far'' part defined as
  $P_{\mathrm{far}} \gets X \setminus \cup_{y \in Y} P_y$. For each $y \in Y$, we say that $P_y$ is a ``near'' part and refer to $y$ as its \emph{center}.
\end{itemize}

Some observations: the randomness is used in \textsc{LDD} only in the
choice of $\ell \in [a, b]$. In contrast to the CKR low-diameter
decomposition~\cite{CKR04}, this procedure \emph{does not} consider
the points in $Y$ in random order. However, the following lemma, which
bounds the expected number of parts of this LDD intersected by a
``test'' ball $B$, suffices for our purposes. Note that, while the
parts are all subsets of $X$, the test ball $B$ is not required to be
a subset of $X$.

\begin{lemma}
  \label{lem:bound_intersections}
  Let $B$ be a ball of radius $r_B$, let $Y' \sse Y$ and let $t$ be the number of
  points in $Y'$ at a distance $\le b + r^{}_B$ from $c^{}_B$. Then,
  the expected number of parts in $\{P_y \mid y \in Y'\} \cup \{P_{\text{far}}\}$ from \textsc{LDD}$(X, Y, a, b)$ that
  intersect $B$ is at most $1 + 2t \cdot
  \frac{r^{}_B}{b-a}$.
\end{lemma}

\begin{proof}
  Define a ball $C = \Ball(c, r)$ as \emph{cutting} ball
  $B = \Ball(c_B, r_B)$ if $C \cap B \neq \emptyset$ and
  $B \nsubseteq C$; both balls are defined with respect to the
  original point set $P$. For each $y \in Y$, let $I_y$ be an
  indicator random variable indicating whether $\Ball(y, \ell)$ cuts
  $B$. We first claim that the number of parts from $\{P_y \mid y \in Y'\} \cup \{P_{\text{far}}\}$ that intersect
  $B$ is at most $1 + \sum_{y \in Y'} I_y$. We consider two cases:

  \textbf{Case 1.} $\nexists y \in Y'$ such that
  $B \subseteq \Ball(y, \ell)$. Thus, the number of intersections is
  at most $1 + \sum_{y \in Y'} I_y$, since the far part contributes at
  most $1$ and each near part $P_y$ contributes at most $I_y$.

  \textbf{Case 2.} $\exists y \in Y'$ such that
  $B \subseteq \Ball(y, \ell)$. Let $y_1$ be the first such point in the
  order chosen by the LDD procedure. For any $y\in Y'$ that appears before
  $y_1$ such that $P_y$ intersects $B$, $\Ball(y, \ell)$ must cut
  $B$. For any $y \in Y'$ that appears after $y_1$, the part $P_y$ does not
  intersect $B$, since whole of $B \cap X$ is removed when $y_1$ is
  processed. The far part that is formed in the end does not intersect
  $B$ either. Thus, the number of intersections is at most
  $1 + \sum_{y \in Y'} I_y$, since $y_1$ contributes at most $1$, each $y \in Y' \setminus \{y_1\}$ contributes at most $I_y$ and the far part
  contributes $0$.

  Now fix any $y \in Y'$. Let $h := \min_{p \in B} d(y, p)$. For $\Ball(y, \ell)$
  to cut $B$, it must be that $\ell \in [h, h + 2 r^{}_B]$. If
  $d(y, c^{}_B) > b + r^{}_B,$ we have $h > b$ and thus $I_y =
  0$. Else, we have $\EE[I_y] \le \frac{2r^{}_B}{b - a}$, establishing
  the lemma statement.
\end{proof}

\subsection{LMP Phase I: Creating the Hierarchical Partition}
\label{sec:lmp-phase-i}

\paragraph{Selecting Radii Thresholds.} First, we select a sequence of radii thresholds as follows: Let $L = \lceil \frac{e^{1200}}{\eps}\rceil$ and set $a_0=0$. Choose $\sigma$ uniformly at random from $\{0, 1, \ldots L-1\}$ and set $a_1 = \lambda\,2^\sigma$. For each $i \ge 2$ let $a_i = a_1 2^{L(i-1)}$. Let $t$ be the smallest positive integer such that $a_t \geq \lceil\frac{10k}{\eps}\rceil$ (recall the assumption from~\Cref{lem:reduction:radii} that all distances are integers up to $\lceil\frac{10k}{\eps}\rceil$). For each ball $B$, let $\lo^{}_B$ denote the radius threshold just lower than $r^{}_B$ and let $\hi^{}_B$ denote the radius threshold just higher than (or equal to) $r^{}_B$. Formally:
\[\lo^{}_B = \max\{a_i: a_i < r^{}_B\}, \quad \hi^{}_B = \min\{a_i: a_i \geq r^{}_B\},\]
with the convention that $\lo^{}_B = 0$ for all $B$ such that $r^{}_B =0$. \textsc{RadiiThresholds} (\Cref{alg:radii-thresholds}) gives the pseudocode for selecting these thresholds. The following lemma bounds the expected values of $\EE[\frac{\lo^{}_B}{r^{}_B}]$ and $\EE[\frac{r^{}_B}{\hi^{}_B}]$. Informally, it states that on an average the radii thresholds are far away from the radius of any fixed ball.

\begin{algorithm}
    \DontPrintSemicolon
    \caption{\textsc{RadiiThresholds}$(\lambda, k, \eps)$}
    \label{alg:radii-thresholds}
    \KwIn{Parameters $\lambda > 0$, $k$, and $\eps > 0$.}
    \KwOut{An index $t$ and the threshold sequence $a=(a_0,\ldots,a_t)$.}
    $L \gets \lceil e^{1200}/\eps\rceil$\;
    $a_0 \gets 0$\;
    Choose $\sigma$ uniformly at random from $\{0,1,\ldots,L-1\}$\;
    $a_1 \gets \lambda 2^\sigma$\;
    $t \gets \min\{j \in \mathbb{Z}_{\geq 1} : a_1 2^{L(j-1)} \geq \lceil 10k/\eps \rceil\}$\;
    \lFor{$i = 2,3,\ldots,t$}{
        $a_i \gets a_1 2^{L(i-1)}$
    }
    \Return{$(t, (a_0,\ldots,a_t))$}\;
\end{algorithm}

\begin{lemma}
    \label{lem:radii_far_from_thresholds}
    For any ball $B$ with $0 < r^{}_B \leq a_t$, $\EE_\sigma\left[\frac{\lo^{}_B}{r^{}_B}\right] \le \frac{2}{L}$ and $\EE_\sigma\left[\frac{r^{}_B}{\hi^{}_B}\right] \le \frac{2}{L}$.
\end{lemma}

\begin{proof}
Let $m = \lceil \log_2(r^{}_B/\lambda)\rceil$. If $m \le 0$, then $r^{}_B \le \lambda$ and thus $\lo^{}_B = 0$, $\hi^{}_B = \lambda2^{\sigma}$. Thus $\EE\left[\frac{\lo^{}_B}{r^{}_B}\right] = 0$ and
\[\EE\left[\frac{r^{}_B}{\hi^{}_B}\right] \leq \frac{1}{L}\sum_{\sigma=0}^{L-1} \frac{\lambda}{\lambda 2^{\sigma}} < \frac{2}{L}.\]

If $m \ge 1,$ then $r^{}_B \in (\lambda 2^{m-1}, \lambda2^m]$. Let $h$ be the smallest non-negative integer such that $m + h$ is equivalent to $\sigma$ modulo $L$. Then, $\hi^{}_B = \lambda 2^{m+h}$ and $\lo^{}_B \le \lambda 2^{m+h-L}$. Since $\sigma$ is uniformly distributed across $\{0, 1, \ldots L - 1\}$, so is $h$. Consequently,
\[\EE\left[\frac{\lo^{}_B}{r^{}_B}\right] \leq \frac{1}{L}\sum_{h=0}^{L-1} \frac{\lambda 2^{m+h-L}}{\lambda 2^{m-1}} < \frac{2}{L},\]
and
\[\EE\left[\frac{r^{}_B}{\hi^{}_B}\right] \leq
  \frac{1}{L}\sum_{h=0}^{L-1} \frac{\lambda 2^m}{\lambda 2^{m+h}} <
  \frac{2}{L}. \qedhere\]
\end{proof}
\paragraph{Level-wise partitions.} Let $\cC$ be the set of balls certified to cover $P'$, that is
\[\cC = \left\{C \in \cB: \opt_{f, \lambda}(C \cap P') \geq \frac{r^{}_C + \lambda}{3}\right\}.\]
For each level $i \in \{1, 2, \ldots t\}$, we compute a partition $\cP_i$ as follows. Let $Z_i$ be the set of points contained in certified balls with radii in $(a_{i-1}, a_i]$, that is
\[Z_i = \bigcup_{C \in \cC: r^{}_C \in (a_{i-1}, a_i]} C.\]

We then compute a $6a_i$-net $N_i$ of $Z_i$ and set $\cP_i$ to be the
partition returned by \textsc{LDD}$(P', N_i, 8a_i, 9a_i)$, where each
near part $P_s$ (and any child node it forms) stores its defining net
point $s \in N_i$. Note that the sets $Z_i, N_i$ remain subsets of $P$ and do not need to lie in $P'$. \textsc{Partition} (\Cref{alg:partition}) gives the pseudocode for this construction.

\begin{algorithm}
    \DontPrintSemicolon
    \caption{\textsc{Partition}$(P',a,i)$}
    \label{alg:partition}
    \KwIn{Client set $P' \subseteq P$, threshold sequence $a=(a_0,\ldots,a_t)$ with $a_0=0$, level $i \in \{1,\ldots,t\}$.}
    \KwOut{A partition $\cP_i$ of $P'$}
    $\cC \gets$ set of certified balls\\
    $Z_i \gets \bigcup\{C \in \cC : a_{i-1} < r^{}_C \leq a_i\}$\;
    $N_i \gets \textsc{Net}(Z_i, 6a_i)$\;
    $\cP_i \gets \textsc{LDD}(P', N_i, 8a_i, 9a_i)$\;
    \Return{$\cP_i$}\;
\end{algorithm}

We now note some useful properties of $\cP_i$. First, we observe that each optimal ball with radius in the range $(a_{i-1}, a_i]$ is far away from the far part of $\cP_i$.

\begin{lemma}
\label{lem:far_part_far}
    Let $B \in \OPTlambda(P')$ be such that $r^{}_B \in (a_{i-1}, a_i]$. For any point $p \in B$ and any point $q$ in the far part of $\cP_i$, $d(p, q) > 2a_i$.
\end{lemma}
\begin{proof}
    Since $p \in B$ and $r^{}_B \in (a_{i-1}, a_i]$, we have $p \in Z_i$. Thus, there exists $s \in N_i$ such that $d(s, p) \le 6a_i$. Any point $q$ with $d(p, q) \le 2a_i$ therefore satisfies $d(s, q) \le 8a_i$. The radius $\ell$ used to find $\cP_i$ is chosen uniformly at random from $[8a_i, 9a_i]$ and, in particular, is always $\ge 8a_i$. The far part is exactly the set of points whose distance from every net point is $> \ell$ and hence the lemma statement follows.
\end{proof}

Now, we want to argue that in expectation, optimal balls intersect few ``significant'' parts of $\cP_i$. Later steps of our algorithm will ensure that, when we reach level $i$, we have already incorporated optimal balls of radii $> a_i$. Thus, we focus on optimal balls with radius at most $a_i$. For each net point $s \in N_i$, let $C_s$ be an arbitrary certified ball that contains $s$ and has radius in $(a_{i-1}, a_i]$ (it exists since $N_i \subseteq Z_i$). Call a net point $s$ (and the corresponding part $P_s$ of $\cP_i$) \emph{significant} if no point inside $C_s$ is contained inside any optimal ball of radius $> a_i$. The set of significant net points is unknown. Nevertheless, the following lemma helps us bound the number of significant net points close to any fixed point.

\begin{lemma}
\label{lem:num_close_net_points_small}
    Fix any $p \in P$. For any $R \geq 0$, the number of significant net points at distance $\le R$ from $p$ is at most $\frac{3(R + 4a_i + \lambda)}{a_{i-1} + \lambda}$.
\end{lemma}
\begin{proof}
    Let $S$ be the set of significant net points at distance $\le R$ from $p$. For each $s \in S$, let $\cD_s$ be the set of optimal balls that intersect $C_s$. By the definition of significant net points any ball in $\cD_s$ has radius $\le a_i$ for each $s \in S$. Since $C_s$ is certified, we have $\opt_{f,\lambda}(C_s \cap P') \ge \frac{r^{}_{C_s} + \lambda}{3} \ge \frac{a_{i-1} + \lambda}{3}$. The balls in $\cD_s$ cover $C_s \cap P'$. Thus, we have
    \[\sum_{B \in \cD_s} (r^{}_B + \lambda) \geq \frac{a_{i-1} + \lambda}{3}.\]

    Now, we claim that $\cD_{s_1} \cap \cD_{s_2} = \emptyset$ for any $s_1 \neq s_2 \in S$. Suppose not and let $B \in \cD_{s_1} \cap \cD_{s_2}$. Then, there exists $p' \in B \cap C_{s_1}$, and $q' \in B \cap C_{s_2}$ with $d(p', q') \leq 2a_i$ (since $r^{}_B \leq a_i$). Also, $d(s_1, p') \leq 2a_i$ and $d(s_2, q') \leq 2a_i$ since $s_1, p' \in C_{s_1}$ and $s_2, q' \in C_{s_2}$. This implies $d(s_1, s_2) \leq 6a_i$ contradicting that any two net points in $N_i$ are $> 6a_i$ away from one another. Thus, we get
    \[\sum_{B \in \cup_{s \in S}\cD_s} (r^{}_B + \lambda) = \sum_{s \in S}\sum_{B \in \cD_s} (r^{}_B + \lambda) \geq |S|\,\frac{a_{i-1} + \lambda}{3}.\]

    Note that for any $s \in S$, the ball $\Ball(p, R + 2a_i)$
    contains the whole of $C_s$, and thus the ball $\Ball(p, R + 4a_i)$ covers each ball in $\cD_s$. Thus, by the optimality of $\OPTlambda(P')$ we get:
    \[|S|\,\frac{a_{i-1} + \lambda}{3} \leq R + 4a_i + \lambda,\]
    Rearranging, we get
    \[|S| \leq \frac{3(R + 4a_i + \lambda)}{a_{i-1} + \lambda}. \qedhere\]
\end{proof}

Let us also call the far part significant. The following lemma bounds the number of significant parts that can intersect a ball $B$.

\begin{lemma}
\label{lem:num_copies}
Fix a ball $B \in \cB$ with $r^{}_B \leq 2a_i$. The expected number of significant parts of $\cP_i$ that intersect $B$ is at most $1 + 96 \frac{r^{}_B}{a_{i-1} + \lambda}$.
\end{lemma}
\begin{proof}
    Substituting $R = r^{}_B + 9a_i$ in~\Cref{lem:num_close_net_points_small}, we get that the number of significant net points at a distance $\leq r^{}_B+9a_i$ from $c^{}_B$ is at most
    \[\frac{3(r^{}_B + 9a_i+4a_i + \lambda)}{a_{i-1} + \lambda} \leq \frac{3(15a_i + \lambda)}{a_{i-1} + \lambda},\]
    as $r^{}_B \leq 2a_i.$ Now, substituting $b = 9a_i$ in~\Cref{lem:bound_intersections}, we get that  the expected number of significant parts of $\cP_i$ that intersect $B$ is at most
    \[1 + 6 \frac{15 a_i + \lambda}{a_{i-1} + \lambda} \cdot \frac{r^{}_B}{a_i} \leq 1 + 96 \frac{r^{}_B}{a_{i-1} + \lambda},\]
    where the inequality uses $a_i \geq \lambda$ for all $i \geq 1$.
\end{proof}

\begin{figure}[tbp]
    \centering
        \begin{tikzpicture}[
        x=0.95cm, y=0.8cm, font=\small,
        vertex/.style={circle, draw=black!75, fill=white, inner sep=0pt, minimum size=4pt},
        tree edge/.style={draw=black!75, line width=0.5pt}
    ]
        \node[anchor=east] at (0.2,9.3) {Radius};
        \node at (2.05,9.3) {Radius range};
        \node at (4.15,9.3) {Level};
        \node at (9.5,9.3) {Hierarchical partition $\cT$};

        \foreach \bottom/\top in {7.6/8.7,6.5/7.6,4.6/5.7,3.5/4.6,1.6/2.7}{
            \fill[blue!5] (0.65,{\bottom+0.08}) rectangle (3.45,{\top-0.08});
        }
        \draw (0.45,8.7) -- (0.45,6.5);
        \draw (0.45,5.7) -- (0.45,3.5);
        \draw (0.45,2.7) -- (0.45,1.6);
        \foreach \y/\boundary in {8.7/a_t,7.6/a_{t-1},6.5/a_{t-2},5.7/a_i,4.6/a_{i-1},3.5/a_{i-2},2.7/a_1,1.6/{a_0=0}}{
            \draw (0.3,\y) -- (0.65,\y);
            \node[anchor=east] at (0.2,\y) {$\boundary$};
        }
        \foreach \y in {6.1,3.1}{
            \node[font=\scriptsize] at (0.45,\y) {$\vdots$};
            \node[font=\scriptsize] at (2.05,\y) {$\vdots$};
        }
        \foreach \y in {6.65,3.65}{
            \node[font=\scriptsize] at (4.15,\y) {$\vdots$};
        }
        \foreach \y/\radiuslower/\radiusupper in {8.15/a_{t-1}/a_t,7.05/a_{t-2}/a_{t-1},5.15/a_{i-1}/a_i,4.05/a_{i-2}/a_{i-1},2.15/0/a_1}{
            \node at (2.05,\y) {$(\radiuslower,\radiusupper]$};
        }
        \foreach \y/\treelevel in {8.7/t,7.6/{t-1},5.7/i,4.6/{i-1},2.7/1,1.6/0}{
            \node at (4.15,\y) {$\treelevel$};
            \draw[black!20, densely dotted] (4.65,\y) -- (13.8,\y);
        }

        \node[vertex] (root) at (9.5,8.7) {};
        \node[right=14pt, fill=white, inner sep=1pt] at (root) {$(P',t)$};
        \foreach \x [count=\j] in {7.25,11.75}{
            \node[vertex] (upper\j) at (\x,7.6) {};
            \draw[tree edge] (root) -- (upper\j);
        }
        \foreach \x [count=\j] in {6.1,8.35,10.65,12.9}{
            \node[vertex] (middle\j) at (\x,5.7) {};
        }
        \foreach \parent/\leftchild/\rightchild in {1/1/2,2/3/4}{
            \draw[tree edge, dashed] (upper\parent) -- (middle\leftchild);
            \draw[tree edge, dashed] (upper\parent) -- (middle\rightchild);
        }
        \node[right=3pt, fill=white, inner sep=1pt] at (middle2) {$(X,i)$};
        \foreach \x/\branchcount [count=\j] in {6.1/1,7.2/2,8.35/3,9.5/1,10.2/2,11.1/1,12.35/3,13.45/2}{
            \node[vertex] (child\j) at (\x,4.6) {};
            \node[vertex] (bottom\j) at (\x,2.7) {};
            \draw[tree edge, dashed] (child\j) -- (bottom\j);
            \foreach \branchindex in {1,...,\branchcount}{
                \draw[tree edge] (bottom\j) -- ({\x+0.32*(\branchindex-(\branchcount+1)/2)},1.6) node[vertex] {};
            }
        }
        \foreach \parent/\childindex in {1/1,2/2,2/3,2/4,3/5,3/6,4/7,4/8}{
            \draw[tree edge] (middle\parent) -- (child\childindex);
        }
    \end{tikzpicture}
    \caption{Radii boundaries and tree levels, with $a_0=0$ and $a_1=\lambda 2^\sigma$. At level $i>0$, the radius range is $(a_{i-1},a_i]$; in particular, level $1$ uses $(0,a_1]$. The partition $\cP_i$ forms children at level $i-1$. The root has level $t$, and the leaves have level $0$.}
    \label{fig:partition-levels}
\end{figure}
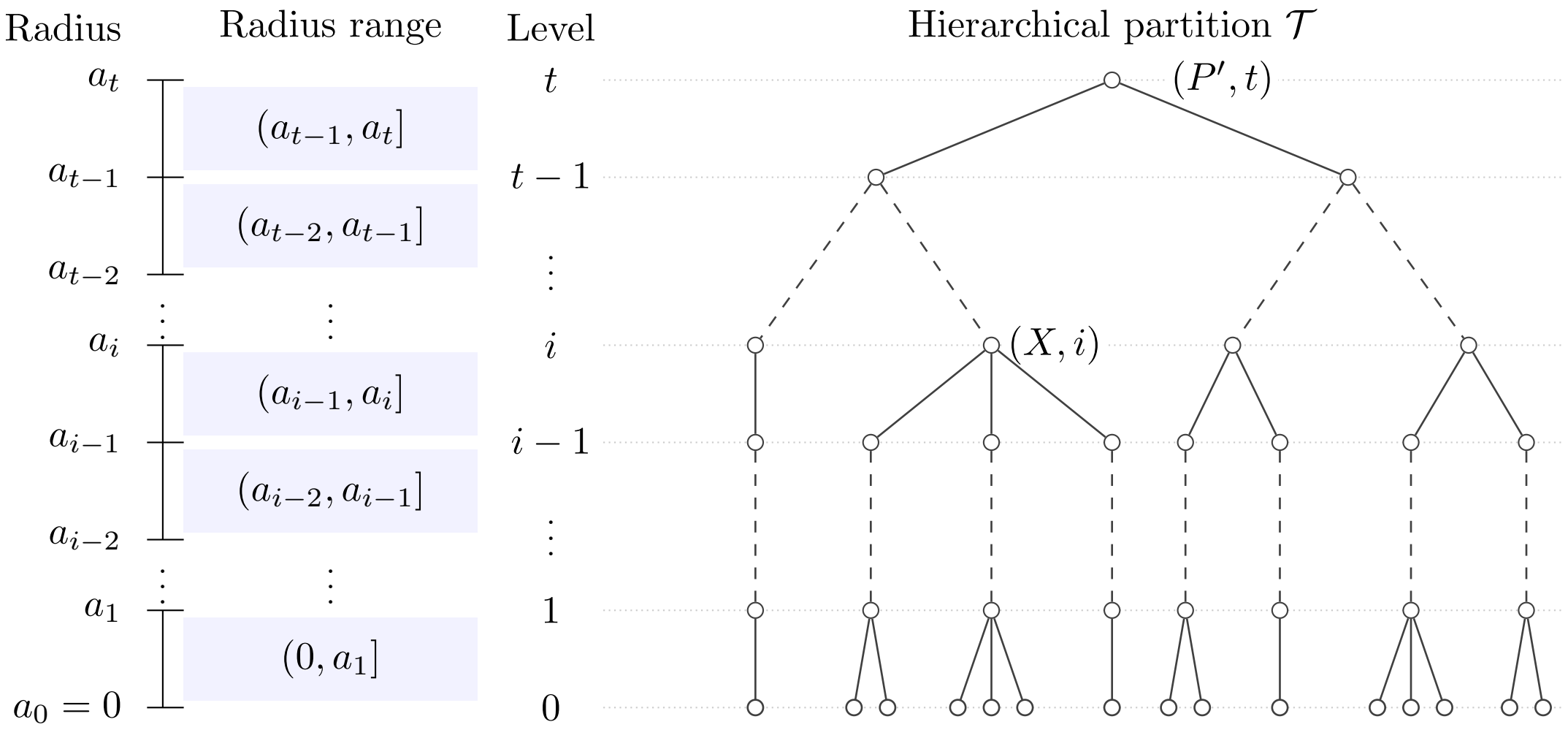

\paragraph{The hierarchical partition.} Now we create a hierarchical partition, represented by a tree $\cT$ with each node having two attributes, a set of points, and a level parameter. The root is represented by the node $(P', t)$. Then, we recursively compute the children as follows: for each node $(X, i)$ with $i > 0$ and for each part $Q$ of $\cP_i$ satisfying $Q \cap X \neq \emptyset$, add a node $(Q \cap X, i - 1)$. We say that the part $Q$ \emph{forms} the child $(Q \cap X, i-1)$. If the far part of $\cP_i$ intersects $X$, then the corresponding child is called the ``far child'' of $(X, i)$. Each other child shall be referred to as a ``near child''. \Cref{fig:partition-levels} illustrates the correspondence between tree levels and radius ranges. The leaves of the tree are all at level $0$. \textsc{HierarchicalPartition}(\Cref{alg:hierarchical-partition}) contains the complete pseudo-code for this phase. We bound the size of the hierarchical partition $\cT$ below.
\begin{claim}
\label{clm:tree_size}
    For any $\lambda \in [\frac{\eps}{k}, \frac{10k}{\eps}]$, the number of nodes in the hierarchical partition $\cT$ is at most $O(n \log n)$, and~\Cref{alg:hierarchical-partition} computes it in polynomial time.
\end{claim}
\begin{proof}
    The nodes at any given level partition $P'$, and each node consists of a non-empty subset of $P'$. Thus, there are at most $|P'| \leq n$ nodes at any level. The number of levels is $t + 1$, where $t$ is the smallest index satisfying $a_t \geq \lceil \frac{10k}{\eps} \rceil$. Since $a_i = a_1 2^{L(i-1)} \geq \lambda 2^{L(i-1)}$ for all $i \ge 1$, and $L = \Theta(1/\eps)$, we get $t = O(1 + \eps \log(k/(\eps \lambda)))$. For any $\lambda \geq \eps/k$, we get $t = O(1 + \eps \log(k/\eps)) = O(\log n)$. Thus, the number of nodes in $\cT$ is at most $O(n \log n)$.~\Cref{alg:hierarchical-partition} computes the set of certified balls in polynomial time and then finds $\cP_i$ for each level $i$ in polynomial time. Thus, the overall runtime is polynomial.
\end{proof}

\begin{algorithm}
    \DontPrintSemicolon
    \caption{\textsc{HierarchicalPartition}$(P', \lambda, k, \eps)$}
    \label{alg:hierarchical-partition}
    \KwIn{The client set $P' \subseteq P$ and parameters $\lambda$, $k$, and $\eps$.}
    \KwOut{A rooted tree $\cT$ representing a hierarchical partition of $P'$, with leaves at level $0$.}
    $(t,a) \gets \textsc{RadiiThresholds}(\lambda, k, \eps)$\;
    $\cC \gets \left\{C \in \cB: \opt_{f, \lambda}(C \cap P') \geq \frac{r^{}_C + \lambda}{3}\right\}$\;
    \For{$i= 1, 2, \ldots, t$}{
        $\cP_i \gets \textsc{Partition}(P', a, i)$\;
    }
    Initialize $\cT$ with the root node $(P',t)$\;
    \For{$i = t, t-1, \ldots, 1$}{
        \ForEach{node $(X,i)$ at level $i$ of $\cT$}{
            \ForEach{$Q \in \cP_i$ such that $Q \cap X \neq \emptyset$}{
                Add $(Q \cap X,i-1)$ as a child of $(X,i)$ in $\cT$\;
            }
        }
    }
    \Return{$\cT$}\;
\end{algorithm}

\section{Phase II: Dynamic Programming on the Hierarchical Partition}

We fix some constants $U = 2^{3L}, K = 14 \cdot 2^L, M= 50 U \cdot 2^L
= 50 \cdot 2^{4L}$. We assume these constants to be globally available to all our sub-routines. Our dynamic programming states will consist of two variables $(X, i)$ and $\cS$, where $(X, i)$ is a node in the hierarchical partition $\cT$, and $\cS$ is a set of balls with radii $> a_i$ and $|\cS| \leq K$. We denote our dynamic program table by $\cD$.

For each ball $B \in \cB$, we define its \emph{partial expansion} and \emph{full expansion} respectively by
\[
B^{\mathrm{par}}=\Ball(c^{}_B,r^{}_B+11\lo^{}_B),
\qquad
B^{\mathrm{full}}=\Ball(c^{}_B,r^{}_B+29\lo^{}_B).
\]
Recall that $\EE[\lo^{}_B/r^{}_B] = O(1/L) = O(\eps)$. So, in expectation both partial and full expansions demand only a slight increment in cost. Furthermore, since $a_i/a_{i-1} = 2^{L} > 29$ for all $i \geq 2$, both these expansions have radius at most $2 \hi^{}_B$. In our dynamic program, a set $\cF$ of balls is penalized according to
\begin{equation}\label{eq:dp-weight}
w(\cF)=\sum_{B\in\cF}\left(\frac{r^{}_B+29\lo^{}_B}{\alpha}+\lambda\right),
\end{equation}
where $\alpha = 1 + \eps$ is a constant. We call this quantity the \emph{weight} of $\cF$. For each $(X, i) \in \cT$ and $\cS \subseteq \cB$ with $|\cS| \leq K$, $\cD[(X, i), \cS]$ stores a set $\cF$ of balls such that $X$ is covered by the full expansions of $\cS \cup \cF$. The balls in $\cS$ are already paid for. We compute entries from level $0$ upwards. The set of full expansions of the balls in $\cD[(P', t), \emptyset]$ cover $P'$, and will form our final solution.

Our argument that the dynamic program computes a solution that satisfies the requirements of~\Cref{thm:lmp_scheme} will only rely on the case when $\cS$ equals the set of optimal balls $B \in \OPT_\lambda(P')$ with radius $r^{}_B> a_{i}$ whose partial expansions intersect $X$ (that is, $B^{\mathrm{par}} \cap X \neq \emptyset$). Thus, while designing our dynamic program, at each node $(X, i)$, we assume that $\cS$ is this set.

\paragraph{Computation at leaf nodes.}
At a leaf node $(X, 0)$, the goal is to cover the set
\[Y = X \setminus \bigcup_{B \in \cS} B^{\mathrm{full}}\]using balls of radii $\leq a_0 = 0$. Thus, we set $\cD[(X, 0), \cS] = \{\Ball(y, 0): y \in Y\}.$
\paragraph{Computation at internal nodes.}
 To compute $\cD[(X, i), \cS]$ for a node $(X, i)$ with $i > 0$ and $|\cS| \leq K$, we will select relevant optimal balls with radii in $(a_{i-1}, a_i]$ and then utilize the stored answers for its children. \textsc{ComputeDP} (\Cref{alg:compute-dp}) provides the pseudo-code for this computation. For the far part, the following claim will allow us to simply pass $\cS$ along to the far child, if any.
 \begin{claim}
 \label{clm:par_misses_far_part}
     For any $B \in \OPTlambda(P')$ with $r^{}_B \in (a_{i-1}, a_i]$, $B^{\mathrm{par}}$ does not intersect the far part of $\cP_i$, if any.
 \end{claim}
 \begin{proof}
     Note that the radius of $B^{\mathrm{par}}$ is $r^{}_B + 11
     a_{i-1} \leq 2a_i$, since $r^{}_B \leq a_i$ and $a_{i-1} \leq a_i/2^L \leq a_i/11$. Thus,~\Cref{lem:far_part_far} proves the claim.
 \end{proof}
 Thus, if there exists a far child $(X_{\mathrm{far}}, i-1)$ of $(X, i)$ in the tree, we can simply include $\cD[(X_{\mathrm{far}}, i-1), \cS_{\mathrm{far}}]$ to the current solution, where $\cS_{\mathrm{far}}$ denotes the subset of balls in $\cS$ whose partial expansions intersect $X_{\mathrm{far}}$ (line~\ref{l:far_child}). For the near children, the following claim explains when an old ball can be forgotten.

\begin{claim}
\label{clm:partial_doesnt_intersect_or_full_covers}
    Let $r^{}_B>a_i$, and let $P_s$ be a near part of $\cP_i$. If $B^{\mathrm{par}}$ intersects $P_s$, then $B^{\mathrm{full}}$ covers all of $P_s$. Also, if $P_s$ is not significant, then the partial expansion of some optimal ball of radius $>a_i$ covers $P_s$.
\end{claim}
\begin{proof}
    Each near part is a subset of points contained within $9a_i$ of its center (the net-point from which the part was formed). Thus, the diameter of $P_s$ is at most $18 a_i \leq 18 \lo^{}_B$. Hence, if $B^{\mathrm{par}}$ intersects $P_s$, that is
    \[\exists p \in P_s \cap \Ball(c^{}_B, r^{}_B + 11\lo^{}_B),\]
    then for any $q \in P_s$, we have
    $d(c^{}_B, q) \leq d(c^{}_B, p) + d(p, q) \leq r^{}_B + 11
    \lo^{}_B + 18 \lo^{}_B \leq r^{}_B + 29 \lo^{}_B$. Thus, the full
    expansion of $B$ covers $P_s$. Furthermore, if $P_s$ is not
    significant, then the certified ball $C_s$ covering the net point
    $s$ used to create $P_s$ intersects an optimal ball $B' \in
    \OPTlambda(P')$ with $r^{}_{B'} > a_i$.
    But since $r_{C_s} \le a_i$ (so $\operatorname{diam}(C_s) \le 2a_i$), $\mathsf{lo}_{B'} \ge a_i$, and $d(q, s) \le 9a_i$ for all $q \in P_s$, we get that the partial expansion of $B'$ covers $P_s$.
\end{proof}
Now, let $(X_1, i-1), \ldots, (X_{h}, i-1)$ be the near children of $(X, i)$. Consider a child $(X_j, i-1)$. If there exists some $B \in \cS$ whose partial expansion intersects $X_j$, then~\Cref{clm:partial_doesnt_intersect_or_full_covers} implies that the full expansion of  $B$ already covers $X_j$ and the corresponding child can be safely skipped. Otherwise, we call the child $(X_j, i-1)$ \emph{active}. For an active child, no partial expansion of any ball in $\cS$ intersects $X_j$. Thus, the partial expansions that intersect $X_j$ can be of optimal balls with radii $\leq a_i$. To use the stored values in $\cD[(X_j, i-1), \cdot]$, we need to select optimal balls with radii in $(a_{i-1}, a_i]$ whose partial expansions intersect $X_j$.

However, we cannot afford to pay for the full expansions of these balls separately for each active child; the upper bound from~\Cref{lem:num_copies} on the number of parts from $\cP_i$ that a ball $B$ can intersect is $1 + 96\frac{r^{}_B}{a_{i-1} + \lambda}$, which can be too large when $r^{}_B \geq a_{i-1}$. To fix this issue, we will share balls among some children so that we rarely pay for the same ball more than once. Note that any set $X_j$ of points that intersects a ball $B$ with $r^{}_B \leq 2 a_i$ must be close to $c^{}_B$. Thus, any two children whose point sets intersect $B$ must also be close to one another. This motivates us forming groups of active children, such that each group has radius $O_\eps(1) \cdot a_i$ and the children close to one another likely end up in the same group. To form these groups, we create a graph $H$ with active children as the vertex set, and an edge between two children if the centers (the net points) of the parts that formed them are within distance $22 a_i$. Then we make clusters in this graph. The exact details of the graph partitioning are given in~\Cref{sec:group_formation}. For now, we assume that these groups have been created and we explain how the recursive calls are made.

Assume for now that the groups have been formed. Each group $G$ is processed by \textsc{SolveGroup} (\Cref{alg:solve-group}), which iterates over the $n^{O_\eps(1)}$ possible choices of the set $\cS_G$ of at most $M$ balls, intended as the optimal balls whose partial expansions intersect at least one child in $G$. For each child $(X_j,i-1)$ in $G$, let $\cS_j$ denote the set of balls in $\cS_G$ whose partial expansions intersect $X_j$. We reject the choice of $\cS_G$ if some $\cS_j$ has more than $K$ balls or refers to an undefined entry. Otherwise, the weight of this choice is
\[
w(\cS_G)+\sum_{(X_j,i-1)\in G}w\bigl(\cD[(X_j,i-1),\cS_j]\bigr),
\]
that is, the cost of the full expansions of the balls in $\cS_G$ plus
the cost of the stored solutions of the children. \textsc{SolveGroup}
returns $\cS_G$ together with the stored solutions of the children for
a choice of minimum cost.
\begin{algorithm}
    \DontPrintSemicolon
    \caption{\textsc{ComputeDP}$((X,i),\cS)$}
    \label{alg:compute-dp}
    \KwIn{A node $(X,i)$ with $i>0$ and a valid state set $\cS$.}
    \KwOut{The computed entry $\cD[(X,i),\cS]$ of the DP table}
    $\cD[(X,i),\cS]\gets\bot$; $\cF\gets\emptyset$\;
    \If{a far child $(X_{\mathrm{far}},i-1)$ exists}{
        $\cS_{\mathrm{far}}\gets\{B\in\cS:B^{\mathrm{par}}\cap X_{\mathrm{far}}\neq\emptyset\}$\;
        $\cF\gets\cD[(X_{\mathrm{far}},i-1),\cS_{\mathrm{far}}]$\label{l:far_child}\;
    }
    $H\gets$ graph on active near children, with edges at net-point distance $\le22a_i$\label{l:form_graph}\;
    \ForEach{$G\in\textsc{FormGroups}(H)$}{ \label{l:formed_group}
        $\cF_G\gets\textsc{SolveGroup}((X,i),G)$\;
        $\cF\gets\cF\cup\cF_G$\;
    }
    $\cD[(X,i),\cS]\gets\cF$\;
    \Return{$\cF$}\;
\end{algorithm}

\begin{algorithm}
    \DontPrintSemicolon
    \caption{\textsc{SolveGroup}$((X,i),G)$}
    \label{alg:solve-group}
    \KwIn{A node $(X,i)$ with $i>0$ and a group $G$ of its active near children $(X_j,i-1)$.}
    \KwOut{The least-weight additional balls for $G$ over all guesses}
    $v^*\gets\infty$; $\cF^*\gets\bot$\;
    \ForEach{$\cS_G\subseteq \{B \in \cB: r^{}_B \in (a_{i-1}, a_i]\}$ with $|\cS_G|\le M$}{
        $\cS_j\gets\{B\in\cS_G:B^{\mathrm{par}}\cap
        X_j\neq\emptyset\}$ for each $(X_j, i-1) \in G$\;
        \If{all $\cS_j$ have size $\le K$}{
            $\cF_j\gets\cD[(X_j,i-1),\cS_j]$ for each $j\in G$\;
            $v\gets w(\cS_G)+\sum_{j\in G}w(\cF_j)$\;
            \If{$v<v^*$}{$v^*\gets v$; $\cF^*\gets\cS_G\cup\bigcup_{j\in G}\cF_j$\;}
        }
    }
    \Return{$\cF^*$}\;
\end{algorithm}

\subsection{Group formation} \label{sec:group_formation}
The grouping procedure works on any finite graph $H$. Fix $U =
2^{3L}$. Choose $D$ uniformly among the integers from $U+1$ to $2U$,
and choose an independent uniformly random permutation of the
vertices. Assign each vertex to the first permutation vertex within
graph distance $D$. Each group is contained in a graph ball of radius
less than or equal to $2U$. The following standard lemma states that,
any clique likely ends up in the same group. For the sake of
completeness, we provide its proof in the appendix.

\begin{algorithm}
    \DontPrintSemicolon
    \caption{\textsc{FormGroups}$(H)$}
    \label{alg:group_formation}
    \KwIn{A finite graph $H$.}
    \KwOut{A partition $\cG$ of the vertices of $H$.}
    $U \gets 2^{3L}$ \;
    Choose $D$ uniformly from $\{U+1,\ldots,2U\}$\;
    $(v_1,\ldots,v_m)\gets$ a uniformly random permutation of $V(H)$\;
    $\cG\gets\emptyset$; $V\gets V(H)$\;
    \For{$j=1,\ldots,m$}{
        $G\gets\{v\in V:d_H(v_j,v)\le D\}$\;
        \If{$G\neq\emptyset$}{$\cG\gets\cG\cup\{G\}$\;}
        $V\gets V\setminus G$\;
    }
    \Return{$\cG$}\;
\end{algorithm}
\begin{restatable}[]{lemma}{GraphPartition}
\label{lem:clique_cut_prob}
    Let $C \subseteq V(H)$ be a clique in the graph $H$. Suppose there are $m$ vertices $u \in V(H)$ satisfying $d_H(u, C) \leq 2U$. Then, with probability at least $1-\frac{\log m + 1}{U}$, all vertices of $C$ end up in the same group.
\end{restatable}

\subsection{Analysis}

Let us fix the radii threshold sequence $a_0, a_1, \ldots, a_t$, and analyze the expected cost with respect to the randomness in $\cT$ and the calls to \textsc{FormGroups}. For a node $(X, i)$, let $\cS_{X,i}$ denote the set of balls with radius $> a_i$ whose partial expansions intersect $X$. In our analysis, we only consider runs of \textsc{ComputeDP}$((X, i), \cS_{X, i})$ with $|\cS_{X, i}| \leq K$; this need not hold for every node of $\cT$, but we shall prove that it suffices to consider such nodes. We first argue that every active child in such a run must be significant.

\begin{claim}
\label{clm:active_implies_significant}
    In \textsc{ComputeDP}$((X, i), \cS_{X, i})$, every active child is significant.
\end{claim}

\begin{proof}
    Suppose a child $(X_j, i-1)$ was active but insignificant. Then~\Cref{clm:partial_doesnt_intersect_or_full_covers} implies that the partial expansion of some optimal ball $B$ covers the part that formed $(X_j, i-1)$ and thus intersects $X_j$. Thus, $B \in \cS_{X,i}$ intersects $X_j$ implying that $(X_j, i-1)$ is not active, a contradiction.
\end{proof}

We now argue that, the set of active children who intersect the partial expansion of a ball $B$ with $r^{}_B \in (a_{i-1}, a_i]$ must form a clique in $H$.

\begin{claim}
\label{clm:clique_formed}
    Consider the proximity-graph $H$ formed in line~\ref{l:form_graph} in the call to \textsc{ComputeDP}$((X, i), \cS_{X, i})$. Consider some $B \in \cB$ such that $r^{}_B \in (a_{i-1}, a_i]$. Then the set of active children whose point set intersects $B^{\mathrm{par}}$ form a clique in $H$.
\end{claim}
\begin{proof}
    The radius of $B^{\mathrm{par}}$ is at most $a_i + 11 a_{i-1} \leq
    2a_i$.
    Let $p \in X_{j_1} \cap B^{\mathrm{par}}$ and $q \in X_{j_2} \cap B^{\mathrm{par}}$. Let $s_1$ and $s_2$ be the centers (net points) that form $X_{j_1}$ and $X_{j_2}$ respectively. Then, $d(s_1, p) \leq 9a_i$ and $d(s_2, q) \leq 9a_i$ since the radius used to create the partition $\cP_i$ was chosen from $[8a_i, 9a_i]$. Thus,
    $d(s_1, s_2) \leq d(s_1, p) + d(p, q) + d(s_2, q) \leq 9a_i + 2\cdot 2a_i + 9a_i = 22a_i.$
\end{proof}

The following lemma states that, for the graph formed in
line~\ref{l:form_graph}, the number of vertices within distance $U$ of
any clique is bounded.

\begin{lemma}
\label{lem:dist_leq_U_in_H}
     Consider the proximity-graph $H$ formed in
     line~\ref{l:form_graph} in the call to \textsc{ComputeDP}$((X,
     i), \cS_{X, i})$, and let $C$ be any clique in this
     graph. Then, \[|\{v \in V(H): d_H(v, C) \leq 2U\}| \leq 135\,U \cdot 2^L.\]
\end{lemma}
\begin{proof}
    Fix any $c \in C$. Any vertex at distance up to $2U$ from $C$ must have distance at most $2U + 1$ from $c$. Let $Y$ be the set of vertices at distance at most $2U + 1$ from $c$. For each $y \in Y,$ let $s_y$ denote the center of the part in $\cP_i$ that formed $y$. By the definition of $H$, there exists an edge between $y$ and $z$ if and only if $d(y, z) \leq 22 a_i$. Since $d_H(c, y) \leq 2U + 1$ for all $y \in Y$, we have $d(s_c, s_y) \leq 22(2U + 1)a_i$. Also, since each active child is significant (\Cref{clm:active_implies_significant}), $s_y$ must also be significant for all $y \in Y$. But then from~\Cref{lem:num_close_net_points_small}, we get
    \[|Y| \leq \frac{3\dot (22(2U+1)a_i + 4a_i + \lambda)}{a_{i-1} +
        \lambda} \leq \frac{135 U a_i}{a_{i-1} + \lambda} \leq 135 U
      \cdot 2^L. \qedhere\]
\end{proof}
Now, we argue that the expected number of groups that each ball intersects is close to $1$.
\begin{lemma}
    \label{lem:num_groups}
    Fix a ball $B \in \cB$ with $r^{}_B \in (a_{i-1}, a_i]$. Consider the run of \textsc{ComputeDP}$((X, i), \cS_{X, i})$. Then, the expected number of groups containing an active child whose point set intersects $B^{\mathrm{par}}$ is at most
    \[1 + \frac{1}{2^L} \min\left(1, \frac{r^{}_B}{\lambda}\right),\]
    where the expectation is over $\cP_i$ and the call to \textsc{FormGroups}.
\end{lemma}
\begin{proof}

Let $R$ denote the number of active children whose point set
intersects $B^{\mathrm{par}}$. Note that $R$ itself is a random
variable depending on $\cP_i$. From~\Cref{lem:num_copies}, we get
\begin{equation}
\label{eqn:expected_R}
    \EE[R] \leq 1+ 96 \frac{r^{}_B + 11 \lo^{}_B}{a_{i-1} + \lambda} \leq 1 + 2000 \cdot \min(2^L, r^{}_B/\lambda),
\end{equation}
using $r^{}_B \leq a_i, \lo^{}_B \leq r^{}_B \leq a_i$, $a_i/(a_{i-1} + \lambda) \leq 2^L$ and that $a_{i-1} = \lo^{}_B = 0$ when $r^{}_B < \lambda$.

From~\Cref{clm:clique_formed}, these children form a clique in the graph $H$. Let this clique be $C$. Let $g$ be the number of groups containing at least one child that intersects $B^{\mathrm{par}}$. For each $R \geq 1$, observe that
\[g \leq \II[\text{C cut}] \cdot R + (1 - \II[\text{C cut}]) = 1 + \II[\text{C cut}] (R - 1),\]
where $\II[\text{C cut}]$ is an indicator variable which equals $0$ if all nodes of $C$ belong to the same group and $1$ otherwise. From~\Cref{lem:clique_cut_prob} and~\Cref{lem:dist_leq_U_in_H}, we get
\[\EE[\II[\text{C cut}] \mid R] \leq \frac{\log (400U \cdot 2^L)}{U}.\]
Thus, we get that for any $x \ge 0$,
\[\EE[g \mid R = x] \leq 1 + (x-1) \frac{\log (400U \cdot 2^L)}{U}.\]
Note in particular that the above inequality also holds for $x = 0$.
Thus, we get
\begin{equation}
    \begin{aligned}
    \EE[g] &= \sum_{x=0}^{\infty} \Pr[R=x] \cdot \EE[g \mid R=x]\\
    &\leq 1 + \frac{\log (400U \cdot 2^L)}{U} \EE[R-1]\\
    &\leq 1 + 2000 \min\left(2^L,\frac{r^{}_B}{\lambda}\right) \frac{\log (400U \cdot 2^L)}{U}\\
    &\leq 1 + \frac{1}{2^L} \min\left(1, \frac{r^{}_B}{\lambda}\right).
    \end{aligned}
\end{equation}
where the second inequality follows from~\eqref{eqn:expected_R} and the final inequality uses $L = \lceil e^{1200}/\eps\rceil$ and $U = 2^{3L} \gg 2^L$.
\end{proof}

\subsubsection{The Benchmark Solution}

We now create a benchmark solution against which we compare our solution. Let us fix the choice of $\cT$ and all the group formations. We consider a {\it thought experiment}, where given the set $\cO = \OPT_\lambda(P')$ of optimal balls, we create a benchmark solution $\cO'$. Then, we will show that our dynamic programming algorithm outputs a solution $\cF$ whose weight is at most that of $\cO'$, and later we will argue that the weight of $\cO'$ is small in expectation.

 Here $\cO'$ will be a multi-set of balls, and thus might contain multiple copies of the same ball. We construct $\cO'$ recursively, starting at the root $(P',t)$ of $\cT$. At every visited node $(X,i)$, the recursive procedure receives the set
\[\cS_{X,i}=\{B\in\cO:r^{}_B>a_i,\ B^{\mathrm{par}}\cap X\neq\emptyset\}, \]

which is empty for the root. At a visited node $(X, i)$ in the
benchmark creation, we consider the run of \textsc{ComputeDP}$((X, i),
\cS_{X,i})$. We pass the subset $\cS_{X_{\mathrm{far}}, i-1}$ of
$\cS_{X,i}$ to the far child and recursively run the benchmark
creation there. We skip near children intersecting a partial expansion
of some ball in $\cS_{X,i}$. Then, for each group $G$ of active children formed in line~\ref{l:formed_group}, we set
\[
\cS_G=\{B\in\cO:a_{i-1}<r^{}_B\le a_i,\
          B^{\mathrm{par}}\cap\bigcup_{j\in G}X_j\neq\emptyset\},
\]
add all the balls in $\cS_G$ to $\cO'$, pass the subset $\cS_{X_j,i-1}$ of $\cS_G$ to each child $(X_j, i-1)$ and recursively run the benchmark creation there. At leaves visited by the benchmark, we add the required zero-radius balls. The copies selected in different groups or different parents are added separately to $\cO'$.

We now argue that for any fixed choice of the hierarchical partition tree and the group formations, the DP solution is at least as good as the benchmark solution $\cO'$. We first prove that for all visited nodes $(X, i)$ in the benchmark construction, $|\cS_{X,i}|$ and $|\cS_G|$ are bounded by constants. The following claim will help us in our proof.
\begin{claim}
\label{clm:num_intersections_opt}
    Consider a point $p \in P$, and a radius $R \ge 0$. The number of optimal balls $B$ with radii in range $(a_{i-1}, a_i]$ such that $B^{\mathrm{par}}$ intersects $\Ball(p, R)$ is at most
    \[\frac{R + 4a_i + \lambda}{a_{i-1} + \lambda}.\]
\end{claim}
\begin{proof}
    Let $\cS$ denote the set of such balls. Observe that $\Ball(p, R + 4a_i)$ covers all these optimal balls. Hence, by optimality of $\OPTlambda(P')$, we get
    \[|\cS| (a_{i-1} + \lambda) \leq R + 4a_i + \lambda. \qedhere\]
\end{proof}
\begin{lemma}
    \label{lem:benchmark_sets_small}
    Let $(X, i)$ be a node visited by the benchmark construction. Then $|\cS_{X, i}| \le K$. Moreover, if $i > 0$, then $|\cS_G| \leq M$ for each group $G$ formed at the node $(X, i)$.
\end{lemma}
\begin{proof}
    Let us first prove the bound on $|\cS_{X,i}|$. We prove this top to down on the hierarchical tree. At the root node, $\cS_{P', t} = \emptyset$. Now, consider a node $(X, i)$ visited by the benchmark and suppose $|\cS_{X,i}| \le K$. Let us consider the visited children of $(X, i)$.
    \begin{itemize}
        \item {\bf} The far child $(X_{\mathrm{far}}, i-1)$ (if any) satisfies $\cS_{X_{\mathrm{far}}, i-1} \subseteq \cS_{X,i}$ and the required inequality follows.
        \item All near children $(X_j, i-1)$ such that $X_j$
          intersects the partial expansion of some ball in $\cS_{X,i}$
          are skipped. For all other children (the active children),
          $\cS_{X_j, i-1} \cap \cS_{X, i} = \emptyset$, and thus all
          balls in $\cS_{X_j, i-1}$ have radii in the range $(a_{i-1},
          a_i]$. Also, $\radius(X_j) \leq 9 a_i$. Let $s$ denote the
            center of the part in $\cP_i$ that formed $X_j$. Thus $X_j \subseteq
            \Ball(s,
            9a_i)$. Applying~\Cref{clm:num_intersections_opt}, we get
        \[|\cS_{X_j,i}| \leq \frac{13a_i + \lambda}{a_{i-1} + \lambda}
        \leq 14 \cdot 2^L = K.\]
    \end{itemize}
    Similarly, consider the children in a group $G$. In the graph $H$, these children are at a distance at most $2U$ from some vertex $v$ of $H$. Let $Y$ denote the set of points corresponding to $v$ and let $s$ denote the center of the part that formed $Y$. Then for each child $(X_j,i-1) \in G,$ we have
        \[X_j \subseteq \Ball(s, 2U \cdot 22a_i + 9a_i).\]
        Thus, applying~\Cref{clm:num_intersections_opt} gives us
        $|\cS_G| \leq 50U \cdot 2^L = M$.
\end{proof}

\begin{lemma}
\label{lem:dp_beats_benchmark}
    For any fixed choice of the hierarchical partition $\cT$ and of the outcomes of the calls to \textsc{FormGroups}, let $\cF = \cD[(P', t), \emptyset]$, and let $\cO'$ be the constructed benchmark solution. Then, $\bigcup_{B \in \cF} B^{\mathrm{full}}$ covers $P'$ and $w(\cF) \leq w(\cO')$.
\end{lemma}
\begin{proof}
   Let $\cO'_{X, i}$ denote the multi-set of balls added by the benchmark at $(X, i)$ and its descendants. We prove the following two statements by induction on $i$.
    \begin{enumerate}[label=(\alph*)]
        \item \label{ih:weight} For each visited node $(X, i)$, we have $w(\cD[(X, i), \cS_{X, i}]) \leq w(\cO'_{X, i})$.
        \item \label{ih:coverage} For each node $(X, i)$ and each $\cS \subseteq \cB$ with $|\cS| \leq K$ whose balls all have radii $> a_i$, the full expansions of the balls in $\cS \cup \cD[(X, i), \cS]$ cover $X$.
    \end{enumerate}
    The lemma statement then follows by applying both statements to the root with $\cS = \emptyset$. Both statements are immediate for $i = 0$. So, let $i > 0$ and assume that the statements hold at level $i-1$.

    For~\ref{ih:weight}, note that $|\cS_{X, i}| \leq K$ by~\Cref{lem:benchmark_sets_small}. By~\Cref{clm:par_misses_far_part}, the state passed to the far child is exactly $\cS_{X_{\mathrm{far}}, i-1}$. For a group $G$, the algorithm considers the benchmark's guess $\cS_G$ by~\Cref{lem:benchmark_sets_small}. For this guess, $\cS_j = \cS_{X_j, i-1}$ for each child $(X_j, i-1)$ in $G$, since no ball of $\cS_{X, i}$ has a partial expansion intersecting an active child. Thus, by induction, the value of this guess is at most $w(\cS_G) + \sum_{(X_j, i-1) \in G} w(\cO'_{X_j, i-1})$. Since \textsc{SolveGroup} minimizes over all guesses and the benchmark adds nothing for skipped children, summing over the far child and all groups proves~\ref{ih:weight}.

    For~\ref{ih:coverage}, the far child has state $\cS_{\mathrm{far}} \subseteq \cS$, and an active child in a group $G$ has state $\cS_j \subseteq \cS_G$, where $\cS_G$ is the chosen guess. In both cases, the balls in the state have radii $> a_{i-1}$, and hence the child is covered by induction. A skipped child is covered by the full expansion of a ball in $\cS$ by~\Cref{clm:partial_doesnt_intersect_or_full_covers}, since the balls in $\cS$ have radii $> a_i$. The children partition $X$, which proves~\ref{ih:coverage}.
\end{proof}

We now argue that the weight of $\cO'$ is small in expectation. Fix the radii threshold sequence $a_0, a_1, \ldots, a_t$. Consider a ball $B \in \cO$. Let $r^{}_B \in (a_{i-1}, a_i]$ and let $T_u$ denote the number of significant parts (including the far part) that intersect $B^{\mathrm{par}}$.

\begin{lemma}
\label{lem:relevant_nodes}
    The number of nodes $(X, i)$ at level $i$ in $\cT$ visited by the benchmark construction such that $B^{\mathrm{par}} \cap X \neq \emptyset$ is at most $\prod_{u=i+1}^{t} T_u$.
\end{lemma}
\begin{proof}
    We assume empty product to be $1$. The lemma statement is vacuously true if $i = t$. Hence, we assume $i < t$.

    Fix such a node $(X, i)$. Its path from the root is determined by $Q_{i+1}, Q_{i+2}, \ldots Q_t$, where $Q_u \in \cP_u$ and $X = \cap_{u=i+1}^{t}Q_u$.

    We claim that $Q_u$ must be significant for each $u$. To see this, let $(X', u)$ denote the ancestor of $(X, i)$ at level $u$ and let $(X'', u-1)$ be its child on the path between $(X, i)$ and $(X', u)$. Note that $X'' = Q_u \cap X'$. If $Q_u$ was the far part of $\cP_u$, then it is significant by definition. Else, $(X'', u-1)$ must be an active child when processing $(X', u)$ since the benchmark process skips inactive children. Since the paid set at $(X', u)$ is precisely $\cS_{X', u}$,~\Cref{clm:active_implies_significant} implies that $Q_u$ is significant.

    Finally, since $X \subseteq Q_u$ and $B^{\mathrm{par}} \cap X \neq \emptyset$, each $Q_u$ intersects $B^{\mathrm{par}}$. Thus, there are at most $T_u$ choices for $Q_u$ for each $u \in \{i+1, \ldots, t\}$. Since distinct nodes at level $i$ correspond to distinct tuples $(Q_{i+1}, \ldots, Q_t)$, the lemma statement follows.
    \end{proof}

\begin{lemma}
\label{lem:num_copies_benchmark}
    Fix the thresholds $a_0, a_1, \ldots, a_t$ and let $B \in \cO$ with $r^{}_B > 0$. Then, in expectation over the hierarchical partition $\cT$ and the calls to \textsc{FormGroups}, the number of copies of $B$ in $\cO'$ is at most
    \[1 + e^{1161} \frac{r^{}_B}{\hi^{}_B} +  \frac{1}{2^L}\min\left(1, \frac{r^{}_B}{\lambda}\right).\]
\end{lemma}
\begin{proof}
    Let $r^{}_B \in (a_{i-1}, a_i]$. Then, all copies of $B$ must be added at level $i$ nodes. Let us call a node $(X, i)$ relevant if it is visited by the benchmark construction and $B^{\mathrm{par}}$ intersects $X$. For each relevant node, we add as many copies of $B$ to $\cO'$ as the number of groups such that at least one child intersects $B^{\mathrm{par}}$. Irrelevant nodes do not add any copies of $B$ to $\cO'$.

    From~\Cref{lem:relevant_nodes}, the number of relevant nodes is at most $\prod_{u=i+1}^{t} T_u$. From~\Cref{lem:num_copies}, we have
    \[\EE[T_u] \leq 1 + 96\frac{r^{}_B + 11\lo^{}_B}{a_{u-1} + \lambda} \leq 1 + 1152 \frac{r^{}_B}{a_{u-1}} \leq e^{1152 \frac{r^{}_B}{a_{u-1}}},\]
    where we use $\lo^{}_B \leq r^{}_B$. Note that all $T_u$ are independent since the partitions $\cP_u$ are independent. Thus, the expected number of relevant nodes is at most
    \[\prod_{u=i+1}^{t} \exp\left(1152 \frac{r^{}_B}{a_{u-1}}\right) \leq \exp\left(1152 \sum_{u=i+1}^{t} \frac{r^{}_B}{a_{u-1}}\right) \leq \exp\left(1160 \frac{r^{}_B}{\hi^{}_B}\right).\]
    From~\Cref{lem:num_groups}, for each relevant node, the expected number of copies of $B$ added to $\cO'$ are at most $1 + \min(1, r^{}_B/\lambda)/2^L$.
    Thus, in expectation, the total number of copies of $B$ added to $\cO'$ in the benchmark construction is at most
    \begin{align*}
     e^{1160 r^{}_B / \hi^{}_B} \left(1+\frac{1}{2^L} \min\left(1, \frac{r^{}_B}{\lambda}\right)\right)&\leq \left(1 + e^{1160} \frac{r^{}_B}{\hi^{}_B}\right)\left(1+\frac{1}{2^L} \min\left(1, \frac{r^{}_B}{\lambda}\right)\right)\\
     &\leq 1 + e^{1161} \frac{r^{}_B}{\hi^{}_B} + \frac{1}{2^L}\min\left(1, \frac{r^{}_B}{\lambda}\right),
    \end{align*}
     using $e^{ux} \leq 1+e^{u} x$ for all $0 \le x \le 1$.
\end{proof}

The following lemma bounds the expected value of $w(\cO')$.
\begin{lemma}
\label{lem:expected_weight}
    Let $\cO = \OPTlambda(P')$. Then,
    \[\EE[w(\cO')] \leq \cost(\cO) (1 - \frac{\eps}{2}) + \lambda |\cO|,\]
    where the expectation is over the radii thresholds, the hierarchical partition and the group formations.
\end{lemma}
\begin{proof}
    Let us bound the contribution of each ball $B \in \cO$ to $w(\cO')$. Let $n^{}_B$ denote the number of copies of $B$ in $\cO'$. The expected contribution of $B$ to $w(\cO')$ is therefore
    \begin{equation}
    \label{eqn:contribution}
        \begin{aligned}
    \EE\left[n^{}_B \left(\frac{r^{}_B + 29 \lo^{}_B}{1 + \eps} + \lambda\right)\right] &= \EE\left[\frac{r^{}_B + 29 \lo^{}_B}{1 + \eps} + \lambda\right] + \EE\left[(n^{}_B-1) \left(\frac{r^{}_B + 29 \lo^{}_B}{1 + \eps} + \lambda\right)\right]\\
    &\leq r^{}_B (1 - \tfrac{9}{10}\eps) + \lambda + \EE\left[(n^{}_B-1) \left(\frac{r^{}_B + 29 \lo^{}_B}{1 + \eps} + \lambda\right)\right],
    \end{aligned}
    \end{equation}
    using $\EE[\lo^{}_B/r^{}_B] \leq 2/L$, $L = \lceil e^{1200}/\eps\rceil$ and $0 < \eps \leq 1/10$. For any fixed $a_0, \ldots, a_t$, from~\Cref{lem:num_copies_benchmark}, the expected remaining term over randomness in $\cT$ and group formation is
    \[\EE[n^{}_B - 1] \leq e^{1161} \frac{r^{}_B}{\hi^{}_B} + \frac{1}{2^L} \min \left(1, \frac{r^{}_B}{\lambda}\right).\]
    If $r^{}_B \geq \lambda,$ then $(r_B + 29 \lo^{}_B)/(1+\eps) + \lambda \leq 2r^{}_B + 30 \lo^{}_B$. Substituting this in~\eqref{eqn:contribution}, we get that the expected contribution of $B$ is at most
    \begin{equation*}
    \label{eqn:per_copy_big_ball}
    \begin{aligned}
    &r^{}_B(1-\tfrac{9}{10}\eps)+\lambda + 2r^{}_B \cdot \EE\left[\left(1 +15\frac{\lo^{}_B}{r^{}_B}\right) \left(e^{1161} \frac{r^{}_B}{\hi^{}_B} + \frac{1}{2^L}\right)\right]\\
    &\leq r^{}_B (1 - \tfrac{9}{10}\eps) + \lambda + 2r^{}_B \EE\left[e^{1161}\frac{r^{}_B}{\hi^{}_B} + \frac{1}{2^L} + 15 e^{1161} \frac{\lo^{}_B}{\hi^{}_B} + \frac{15 \lo^{}_B}{2^L r^{}_B}\right]\\
    &\leq r^{}_B(1 - \eps/2) + \lambda,
    \end{aligned}
    \end{equation*}
    where the expectation is over the radii thresholds (that depend on a single random variable, $\sigma$). The final inequality uses $\EE[\lo^{}_B/r^{}_B], \EE[r^{}_B/\hi^{}_B] \leq 2/L$, $\lo^{}_B/\hi^{}_B \leq 2^{-L}$ and $L = \lceil e^{1200}/\eps\rceil$.

    If $0 < r^{}_B < \lambda,$ then substituting $\lo^{}_B = 0$ gives an expected contribution of at most
    \begin{equation*}
    \label{eqn:per_copy_small_ball}
    \begin{aligned}
    &r^{}_B(1 - \tfrac{9}{10}\eps)+\lambda + (r^{}_B + \lambda)\cdot \EE\left[e^{1161} \frac{r^{}_B}{\hi^{}_B} + \frac{1}{2^L} \frac{r^{}_B}{\lambda}\right]\\
    &\leq r^{}_B(1 - \tfrac{9}{10}\eps) + \lambda + 2\lambda \EE\left[e^{1162} \frac{r^{}_B}{L \lambda} + \frac{1}{2^L} \frac{r^{}_B}{\lambda}\right]\\
    &\leq r^{}_B(1 - \eps/2) + \lambda,
    \end{aligned}
    \end{equation*}
    where the first inequality follows since $r^{}_B < \lambda$, $\hi^{}_B = a_1 = 2^{\sigma} \lambda$ and $\EE[2^{-\sigma}] \leq \frac{2}{L}.$ The third inequality follows from $L = \lceil e^{1200}/\eps \rceil$.

    It remains to analyze zero-radius balls. For any $p\in P'$, $\Ball(p, 0)$ is added at some node $(X, 0)$ to $\cO'$ only if $(X, 0)$ is visited by the benchmark construction and the full expansions of the balls in $\cS_{X, 0}$ do not contain $p$. By definition, this means that the optimal balls of non-zero radius do not contain $p$, and thus $\Ball(p, 0) \in \cO$. Furthermore, since the point-sets of the leaves are disjoint, each zero-radius ball can be added only once. Thus, a zero radius ball $B$ contributes $0$ or $\lambda$ if $B \in \cO$, and $0$ if $B \notin \cO$. Thus, summing the above in-equations over all optimal balls yields the lemma statement.
\end{proof}

\subsubsection{Proof of \Cref{thm:lmp_scheme}}

Recall the theorem statement:
\LMPScheme*

\begin{proof}
    Let $\cO = \OPTlambda(P')$, $\cF = \cD[(P',t), \emptyset]$ and
    $\cS = \{ B^{\mathrm{full}} \mid B \in \cF\}$.
    If $\cost(\cO) = 0$, then $\cost_{\lambda}(\cO) = \lambda |P'|$. It is easy to verify inductively that $w(\cD[(X, i), \emptyset]) \leq \lambda |X|$ for each node $(X, i)$ of $\cT$. Thus, in this case, we are already done. Hence, we assume $\cost(\cO) \geq 1$. From~\Cref{lem:dp_beats_benchmark} and~\Cref{lem:expected_weight}, we get
    \[\EE[w(\cF)] \leq \EE[w(\cO')] \leq \cost(\cO) (1 - \eps/2) + \lambda |\cO| \leq \cost_\lambda(\cO) - \eps/2.\]

    Also, note that $\cost_\lambda(\cO) \leq \lambda n \leq \frac{10 k n}{\eps}$. Using Markov's inequality,
    \begin{equation*}
        \Pr[w(\cF) > \cost_{\lambda}(\cO)] \leq \frac{\cost_{\lambda}(\cO) - \eps/2}{\cost_{\lambda}(\cO)}
        \leq 1 - \frac{\eps^2}{20 kn}.
    \end{equation*}

    We run our solution $O(\frac{n^2}{\eps^2} \log (n/\eps))$ times and output the set $\cS^\star$ of balls corresponding to the smallest $w(\cF)$. Now, $\cost(\cS^\star)/(1+\eps) + \lambda|\cS^\star| = w(\cF)$ and from~\Cref{lem:dp_beats_benchmark}, $\cS^\star$ covers $P'$. Thus $\cS^\star$ satisfies the requirements of the theorem statement.

    It remains to bound the runtime. From~\Cref{clm:tree_size}, there
    are $O(n \log n)$ nodes in the tree, and for each we consider
$O(n^{2K})$ subsets $\cS \subseteq \mathcal{B}$ of size at most $K = 14 \cdot 2^L = 2^{O(1/\varepsilon)}$. Each node has at most $n$ children. Thus, for each state in the dynamic program, we form at most $n$ groups. For each group $G$, we iterate over $O(n^{2M})$ possibilities of $\cS_G$, where $M = 50 \cdot 2^{4L} = 2^{O(1/\eps)}$. We run the whole process $O(\frac{n^2}{\eps^2} \log (n/\eps))$ times. Thus, the overall runtime is $n^{2^{O(1/\eps)}}$.
\end{proof}

\section{Ensuring Balls of Bounded Radii}

The bi-point merging part of our algorithm in \Cref{sec:obtaining-bi-point} will require that the LMP algorithm outputs a solution with balls that are ``not too large''. Formally, for some $R \ge 0$, let $\OPT^R_\lambda(P')$ denote the cheapest set of balls that cover $P'$ under opening cost $\lambda$ and the constraint that each ball has radius at most $R$.

Set constants $L = \lceil e^{7100}/\eps \rceil, U = 2^{3L}, K = 84 \cdot 2^L, M = 300U 2^L$, $c_{\max} = 200 U 2^L$ and $r_{\max} = c_{\max} \cdot R$. Note that $c_{\max} = O_{\eps}(1)$. The main theorem of section will be the following:

\begin{restatable}[Bounded-radii LMP scheme]{theorem}{LMPSchemeBoundedRadii}
\label{thm:lmp_scheme_bndd_radii}
For any $\eps > 0$, there exists a randomized algorithm with runtime $n^{2^{O(1/\eps)}}$, that, given any opening cost $\lambda \in [\frac{\eps}{k}, \frac{10k}{\eps}]$, client set $P' \subseteq P$ and radius bound $R$, outputs a set $\cS$ of balls that cover $P'$, with radii $\leq c_{\max} \cdot R$ and
\[\frac{\cost(\cS)}{1 + \eps} + \lambda |\cS| \leq
\cost_{\lambda}(\OPT_{\lambda}^R(P'))\]
with probability at least $1 - \frac{\eps^2}{n^4}$.
\end{restatable}

One natural attempt to incorporate an upper bound on output radii in the algorithm from the previous section is as follows: in the creation of the hierarchical partition, set $t$ as the smallest index $i$ for which $a_i \geq R$, and in the dynamic program, only consider including balls with radii up to $R$. The reason why this fails is subtle. In the previous section, we argue the sparsity of the optimal solution by contradiction (for example, in ~\Cref{lem:num_close_net_points_small}); we say that the set of optimal balls contained inside a ball $B$ does not cost more than $r^{}_B + \lambda$ since otherwise we could have replaced them by $B$. The same argument cannot be applied against $\OPT_{\lambda}^R(P')$ since it is constrained to use radii up to $R$, whereas $B$ might have radius $> R$. Our fix will be to do some pre-processing so that we can still claim sparsity of the optimal solution.

In the rest of the section, let $\cO^R$ denote $\OPT_{\lambda}^R(P')$. We handle the cases $\lambda \ge 6R$ and $\lambda < 6R$ separately.

\subsection{Case I: $\lambda \geq 6R$}
In this case, we output a solution with radii $\leq 6R$.
\begin{lemma}
\label{lem:large_lambda}
When $\lambda \geq 6R$, there exists a polynomial time algorithm that outputs a cover $\cS$ of $P'$ with radii $\leq 6R$ satisfying $\cost_{\lambda}(\cS) \leq \cost_{\lambda}(\cO^R)$.
\end{lemma}
\begin{proof}
We begin with $P'' = P'$ and $\cS = \emptyset$. While $P''$ is non-empty, consider any $p \in P''$. There are two cases:
\begin{enumerate}
    \item $\exists q \in P''$, such that $d(p, q) \in (2R, 4R]$. In this case, we include $B = \Ball(p, 6R)$ to our set $\cS$ and remove the points $B \cap P''$ from $P''$.
    \item $\nexists q \in P''$, such that $d(p, q) \in (2R, 4R]$. Let $B$ denote the smallest ball that covers $\Ball(p, 2R) \cap P''$. We include $B$ to $\cS$ and remove the points $B \cap P''$ from $P''$.
\end{enumerate}

In the first case, note that $p$ and $q$ cannot be covered by the same ball from $\cO^R$ since $d(p, q) > 2R$. Let $B_1, B_2 \in \cO^R$ denote two distinct balls that cover $p, q$ respectively. The ball $B = \Ball(p, 6R)$ included in our solution contains both $B_1, B_2$. Furthermore,
\[\cost_{\lambda}(B) = 6R + \lambda \leq 2\lambda \leq \cost_{\lambda}(B_1) + \cost_{\lambda}(B_2).\]
Thus, we charge the cost of our ball $B$ to $B_1$ and $B_2$.

In the second case, any ball of $\cO^R$ that intersects $\Ball(p, 2R)$ is contained in $\Ball(p, 4R)$. Since there is no point $q \in P''$ with $d(p, q) \in (2R, 4R]$, all the points of $P''$ in such a ball lie in $\Ball(p, 2R) \cap P''$, and are removed in this step. If there exists a single ball $B' \in \cO^R$ that covers all of $\Ball(p, 2R) \cap P''$, then we can charge the cost of our ball $B$ to $B'$ (as $B$ is the smallest ball that covers $\Ball(p, 2R) \cap P''$). Otherwise, there exist at least two balls $B_1, B_2 \in \cO^R$ that intersect $\Ball(p, 2R) \cap P''$, and we charge our ball $B$ to those two balls. Again, we have
\[\cost_{\lambda}(B) \leq 2R + \lambda \leq 2\lambda \leq \cost_{\lambda}(B_1) + \cost_{\lambda}(B_2).\]

Note that no ball of $\cO^R$ is charged more than once, since after a ball is charged, it does not cover any points in $P''$.
\end{proof}

\subsection{Case II: $\lambda < 6R$}
\paragraph{Pre-processing.} For any $X \subseteq P$, recall that $\opt_{f, \lambda}(X)$ denotes the optimum value of the linear program~\eqref{eqn:unrestricted_lp} when balls of any radii can be used. Let $\opt_{f, \lambda}^R(X)$ denote the optimum value of the LP restricted to using balls with radius up to $R$ (equivalently, setting $x^{}_B = 0$ for all balls $B\in \cB$ with $r^{}_B > R$ in~\eqref{eqn:unrestricted_lp}).

We begin with $P'' = P'$ and an empty solution $\cS$. Let us call a ball $B = \Ball(p, \rho)$ \emph{dense} if $\opt_{f, \lambda}^R(B \cap P'') > 2(\rho + \lambda)$. While there exists a dense ball (say $B = \Ball(p, \rho)$) of radius $\rho \in [2R, r_{\max} - 2R]$, we include $B' = \Ball(p, \rho + 2R)$ to $\cS$ and remove the points $B' \cap P''$ from $P''$. Let $\cW \subseteq \cO^R$ denote the set of balls from $\cO^R$ that intersect $B \cap P''$. Then, note that
\[\sum_{W \in \cW} (r^{}_W + \lambda) \geq \opt_{f,\lambda}^R(B \cap P'') > 2 (\rho + \lambda) \geq \rho + 2R + \lambda,\]
where the final inequality uses $\rho \ge 2R$. Thus the ball $B'$ used in our solution can be charged against $\cW$. Again note that, once a ball is charged, it no longer contains any points in $P''$, since each ball of $\cW$ has radius at most $R$ and intersects $B$, and is therefore contained in $B'$.

At the end of the preprocessing step, there are no remaining dense balls with radii in $[2R, r_{\max}-2R]$. Let $\cO^{3R}$ denote the optimal set of balls that cover $P''$  with radii $\leq 3R$ and opening cost $\lambda$.

\begin{claim}
\label{clm:preprocessing}
Let $\cS$ be the set of balls at the end of the preprocessing phase. Then,
    \[\cost_{\lambda}(\cS) + \cost_{\lambda}(\cO^{3R}) \leq \cost_\lambda(\cO^R).\]
\end{claim}
\begin{proof}
    Let $\cO'$ denote the set of balls charged in the pre-processing phase. From the preceding analysis, we have
    \begin{equation}
    \label{eqn:included}
    \cost_{\lambda}(\cS) \leq \cost_{\lambda}(\cO').
    \end{equation}
    Since each charged ball does not intersect the remaining set of
    points \(P''\), we have that $\cO^R \setminus \cO'$ covers $P''$. By definition, we have
    \begin{equation}
        \label{eqn:remaining}
    \cost_{\lambda}(\cO^{3R}) \leq \cost_{\lambda}(\cO^R \setminus \cO').
    \end{equation}
    Adding~\eqref{eqn:included} and~\eqref{eqn:remaining} yields the claim.
\end{proof}

Now, we establish local sparsity in $\cO^{3R}$.
\begin{lemma}[Local sparsity]
\label{lem:local_sparsity}
    For any $p \in P$ and $\rho \leq r_{\max} - 2R$, the total cost of the balls of $\cO^{3R}$ contained inside $\Ball(p, \rho)$ is at most $6(\rho + \lambda).$
\end{lemma}
\begin{proof}
    Let $\cW$ denote the set of balls from $\cO^{3R}$ that lie inside $\Ball(p, \rho)$.

    If $\rho \leq 3R$, then $\Ball(p, \rho)$ contains all balls in $\cW$. Thus, $\cost_{\lambda}(\cW) \leq \rho + \lambda$ by the optimality of $\cO^{3R}$.

    Otherwise, as there are no remaining dense balls with radii in $[2R, r_{\max}-2R]$. Therefore,
    \[\opt_{f, \lambda}^{R}(\Ball(p, \rho) \cap P'') \leq 2(\rho + \lambda).\]

    From~\Cref{lem:3-approx-lp}, we know that the LP rounding algorithm of~\Cref{sec:LP-LMP} guarantees a factor 3 approximation, while using balls with radii at most $3R$. Thus, by the optimality of $\cO^{3R}$, we get
    \[\cost_{\lambda}(\cW) \leq 6 (\rho + \lambda). \qedhere\]
\end{proof}

\paragraph{Running the DP algorithm on the remaining points.} Let $\cS_{\mathrm{pre}}$ denote the set of balls at the end of the preprocessing step. Now that we have the required sparsity of the comparison solution $\cO^{3R}$, we can run our dynamic program algorithm on the client set $P''$, with $\cO^{3R}$ taking the role of the optimal set in the analysis. Since all distances are integers up to $\lceil \frac{10k}{\eps} \rceil$ and a larger $R$ does not change $\cO^R$, we may assume that $R \leq \lceil \frac{10k}{\eps} \rceil$. The algorithm and its analysis are largely the same as before, with the following changes.
\begin{itemize}
    \item \textbf{Radii thresholds.} We use modified constants  $L = \lceil e^{7100}/\eps \rceil, U = 2^{3L}, K = 84 \cdot 2^L, M = 300U 2^L$, and let $t$ be the smallest positive integer such that $a_t \geq 3R$. Thus, each ball of $\cO^{3R}$ has radius at most $a_t$. Also,
    \begin{equation}
    \label{eqn:a_t_bound}
    a_t \leq 3 \cdot 2^L R,
    \end{equation}
    since if $t = 1$, then $a_t = \lambda 2^\sigma < 6R \cdot 2^{L-1}$ as $\lambda < 6R$, and if $t \geq 2$, then $a_t = 2^L a_{t-1} < 2^L \cdot 3R$.
    \item \textbf{Certified balls.} Rounding the unrestricted LP may give balls of radii $> 3R$, so the test from~\Cref{clm:candidate_test} is not valid against $\cO^{3R}$. We instead use the LP restricted to balls of radii up to $R$ for the certification test:
    \[\cC^R = \left\{C \in \cB: r^{}_C \leq 3R,\ \opt_{f, \lambda}^R(C \cap P'') \geq \frac{r^{}_C + \lambda}{3}\right\}.\]
    \item \textbf{Partitions.} The partitions $\cP_i$ are formed as before, with $Z_i$ now being the set of points in $P$ covered by balls in $\cC^R$ having radii in $(a_{i-1}, a_i]$. In the analysis, the \emph{significant} net points among $N_i$ are now defined with respect to $\cO^{3R}$.
\end{itemize}
Note that the LP defining $\cC^R$ is restricted to radii up to $R$, while the balls of $\cO^{3R}$ can have radii up to $3R$. So, we cannot directly lower bound the cost of $\cO^{3R}$ by the LP value. The following claim shows that the lower bound continues to hold.

\begin{claim}
\label{clm:certified_bounded}
The certified balls satisfy the following properties:
\begin{enumerate}[label=(\alph*)]
    \item \label{certified:contains_opt} $\cO^{3R} \subseteq \cC^R$.
    \item \label{certified:lower_bound} For any $C \in \cC^R$ and any set $\cD$ of balls with radii $\leq 3R$ that covers $C \cap P''$, we have $\cost_\lambda(\cD) \geq \frac{r^{}_C + \lambda}{3}$.
\end{enumerate}
\end{claim}
\begin{proof}
     For~\ref{certified:contains_opt}, let $B \in \cO^{3R}$ and suppose that $\opt_{f, \lambda}^R(B \cap P'') < \frac{r^{}_B + \lambda}{3}$. Then,~\Cref{lem:3-approx-lp} yields a set of balls with radii at most $3R$ that cost strictly less than $r^{}_B + \lambda$, contradicting the optimality of $\cO^{3R}$.

    For~\ref{certified:lower_bound}, if $\cD$ contains a ball of radius $> R$, then $\cost_\lambda(\cD) > R + \lambda \geq \frac{r^{}_C + \lambda}{3}$, using $r^{}_C \leq 3R$. Otherwise, $\cD$ is a feasible integral solution of the radius-restricted LP for $C \cap P''$, and thus $\cost_\lambda(\cD) \geq \opt_{f, \lambda}^R(C \cap P'') \geq \frac{r^{}_C + \lambda}{3}$.
\end{proof}

We now bound the number of significant net points, using~\Cref{lem:local_sparsity} in place of the optimality of $\OPTlambda(P')$. This is the analog of~\Cref{lem:num_close_net_points_small}.

\begin{lemma}
\label{lem:num_close_bounded}
Fix $p \in P$, a level $i$ and $\rho \geq 0$ such that $\rho + 4a_i \leq r_{\max} - 2R$. The number of significant net points in $N_i$ at distance $\leq \rho$ from $p$ is at most $\frac{18(\rho + 4a_i + \lambda)}{a_{i-1} + \lambda}$.
\end{lemma}
\begin{proof}
    Let $S$ be the set of these net points, and for each $s \in S$, let $\cD_s$ be the set of balls of $\cO^{3R}$ that intersect $C_s$. Since $\cO^{3R}$ covers $P''$, the set $\cD_s$ covers $C_s \cap P''$, and hence~\Cref{clm:certified_bounded}\ref{certified:lower_bound} gives $\cost_\lambda(\cD_s) \geq \frac{a_{i-1} + \lambda}{3}$. As in~\Cref{lem:num_close_net_points_small}, the sets $\cD_s$ are pairwise disjoint and all their balls are contained in $\Ball(p, \rho + 4a_i)$. Thus,~\Cref{lem:local_sparsity} gives
    \[|S|\,\frac{a_{i-1} + \lambda}{3} \leq 6(\rho + 4a_i + \lambda). \qedhere\]
\end{proof}

This loses a factor of $18/3 = 6$ compared to~\Cref{lem:num_close_net_points_small}, which accounts for the larger constants above. The lemma is applied only with $\rho + 4a_i \leq 45Ua_i$, and by~\eqref{eqn:a_t_bound}, we have $45Ua_i \leq 135U2^LR \leq r_{\max} - 2R$. Carrying these bounds through the analysis of the dynamic program yields the following lemma. For the sake of completeness, we include its proof in~\Cref{sec:app-lmp-bounded}.

\begin{restatable}{lemma}{LMPBoundedDP}
\label{lem:dp_bounded}
Suppose that $\lambda \in [\frac{\eps}{k}, \frac{10k}{\eps}]$ and $\lambda < 6R$. There exists a randomized algorithm running in time $n^{2^{O(1/\eps)}}$ that, given $P''$, outputs a set $\cS_{\mathrm{dp}}$ of balls that cover $P''$, with radii $\leq r_{\max}$ and
\[\frac{\cost(\cS_{\mathrm{dp}})}{1 + \eps} + \lambda |\cS_{\mathrm{dp}}| \leq \cost_{\lambda}(\cO^{3R})\]
with probability at least $1 - \frac{\eps^2}{n^4}$.
\end{restatable}

We can now prove~\Cref{thm:lmp_scheme_bndd_radii}.
\begin{proof}[Proof of~\Cref{thm:lmp_scheme_bndd_radii}]
    If $\lambda \geq 6R$, then~\Cref{lem:large_lambda} suffices, since $\frac{\cost(\cS)}{1 + \eps} + \lambda |\cS| \leq \cost_\lambda(\cS)$.

    Otherwise, we output $\cS = \cS_{\mathrm{pre}} \cup \cS_{\mathrm{dp}}$, which covers $P'$ and has radii $\leq r_{\max} = c_{\max} \cdot R$. By~\Cref{lem:dp_bounded} and~\Cref{clm:preprocessing}, with the required probability,
    \begin{align*}
    \frac{\cost(\cS)}{1 + \eps} + \lambda |\cS| &= \frac{\cost(\cS_{\mathrm{pre}}) + \cost(\cS_{\mathrm{dp}})}{1 + \eps} + \lambda (|\cS_{\mathrm{pre}}| + |\cS_{\mathrm{dp}}|)\\
      &\leq \cost_\lambda(\cS_{\mathrm{pre}}) + \cost_\lambda(\cO^{3R})\\
      &\leq\cost_\lambda(\cO^R). \qedhere
    \end{align*}

\end{proof}

\section{Finding and Rounding Bi-point Solutions}
\label{sec:obtaining-bi-point}

\renewcommand{\myparagraph}[1]{\noindent\textbf{#1}}

In this section, we show how to use the $(1+\eps)$-approximate
Lagrangian-multiplier preserving algorithm from~\Cref{thm:lmp_scheme_bndd_radii} to
get a single solution with cost $(1+\eps)\opt$.  As usual with such an
approach, we start by obtaining a \emph{bipoint solution}; i.e., a
solution that is a convex combination of two integer solutions, one
with fewer-than-$k$ clusters but too high a cost, and another with
reasonable cost but too many clusters, such that their weighted
average has the right size and has reasonable cost.  (See
\Cref{thm:find-BP}.)  We then show how to transform this weighted
average solution into a single integer solution with the right size,
without changing the cost appreciably; this is done in
\Cref{thm:merging_thm}.

\begin{defn}
  A \emph{bipoint solution} for a point set $X \sse P$ is a tuple
  $\sol_{bp} = (\sol_a, \sol_b, \theta)$, where each clustering
  $\sol_a, \sol_b$ covers all the points in $X$, and
  $\theta \in [0,1]$. The size of the bipoint solution is defined as $|\sol_{bp}| := \theta \, |\sol_a| + (1-\theta) \, |\sol_b|$, and the cost of
  the bipoint solution is defined as
  $\cost(\sol_{bp}) := \theta\, \cost(\sol_a) + (1-\theta)\,
  \cost(\sol_b)$.
\end{defn}
As in the previous section, we fix constants $L = \lceil e^{7100}/\eps \rceil, U = 2^{3L}, K = 84 \cdot 2^L, M = 300U 2^L$, $c_{\max} = 200 U 2^L$.

\begin{restatable}[Finding a Bi-point Solution]{theorem}{FindBipoint}
  \label{thm:find-BP}
  Fix $\eps \in (0, \nf1{10})$. There is a randomized algorithm running in time $n^{O_\eps(1)}$ that produces a collection of at most $n^{2c_{\max}/\eps^4}$ pairs $(\sol_0, \sol_{bp})$, where $\sol_0$ is a set of $k_0 \leq k$ balls and $\sol_{bp} = (\sol_1, \sol_2, \theta)$ is a bipoint solution for the uncovered point set $X = P \setminus \bigcup_{B \in \sol_0} B$ of size $|\sol_{bp}| \leq k - k_0$. With high probability, at least one pair in the collection satisfies $\cost(\sol_0) + \cost(\sol_{bp}) \leq (1+O(\eps))\, \opt$, and each cluster in $\sol_1 \cup \sol_2$ has radius at most $\eps^4 \opt$.
\end{restatable}
Given the LMP algorithm, this step is somewhat standard, and we defer
the details to \Cref{sec:app-BP}. At a high level, the idea is the
following: we first guess the largest $c_{\max}/\eps^4$ balls in the optimal solution
to ensure that the remaining balls have very small radius; this is the
set $\sol_0$. If the remaining uncovered points are called $X$, then
we use the LMP algorithm to find two (very close) values
$\lambda_1 > \lambda_2$ such that the corresponding solutions
$\sol_1, \sol_2$ both cover $X$. The LMP property is now crucially
used to show the other properties; see~\S\ref{sec:app-BP} for details.

Next, we give an algorithm that takes such a weighted average of two
sets of balls and returns a single solution with at most $k$ balls
that approximately preserves the total cost.

\begin{theorem}
  \label{thm:merging_thm}
  Fix $\eps \in (0, \nf1{10})$.  There exists a polynomial-time
  algorithm that, given a bipoint solution
  $\sol_{bp} = (\sol_1, \sol_2, \theta)$ for a subset $X \sse P$ of
  points where each cluster in $\sol_1, \sol_2$ has radius at most
  $R$, outputs a collection $\sol_{mix}$ that covers $X$ using at most
  $\theta |\sol_1| + (1-\theta) |\sol_2|$ clusters, such that
  \[\cost(\sol_{mix}) \leq (1 + O(\eps))\cdot\cost(\sol_{bp}) + O(R/\eps^3).\]
\end{theorem}

If we apply \Cref{thm:merging_thm} starting with the good bipoint
solution promised by \Cref{thm:find-BP}, on the point set $X = P \setminus \bigcup_{B \in \sol_0} B$ not covered by $\sol_0$, and then add $\sol_0$ to the resulting collection $\sol_{mix}$, we get a solution $\sol_0 \cup \sol_{mix}$ of at most $k_0 + (k - k_0) = k$ clusters of cost at most
\[ \cost(\sol_0) + (1 + O(\eps))\cdot\cost(\sol_{bp}) + O(R/\eps^3) \leq (1+O(\eps))\cdot \opt. \]

\subsection{The MergeSolutions Procedure}
\label{sec:merg-proc}

In this section, we develop a recursive procedure
\textsc{MergeSolutions} that takes as input the set $X \sse P$ of
points and the bipoint solution $(\sol_1, \sol_2, \theta)$ for this
set $X$.
The procedure also receives the promised upper bound $R := \max_{B \in \sol_1 \cup \sol_2} r^{}_B$ on the radii,
the distances $d(\cdot, \cdot)$ and error parameter
$\eps \in (0, \nf1{10})$ as global information. The main lemma is
the following:

\begin{lemma}
  \label{lem:bipoint_merging_lem}
  There is a procedure \textsc{MergeSolutions}
  whose output $\cS$
  satisfies:
  \begin{enumerate}[nosep]
  \item $\cS$ covers $X$.
  \item $|\cS| \leq \theta |\sol_1| + (1-\theta) |\sol_2|$, and
  \item $\cost(\cS) \leq (\theta \cost(\sol_1) + (1-\theta)
    \cost(\sol_2)) (1 + 2 \eps) + \frac{R}{\eps^2} +
    \frac{144R}{\eps^2}\log_+\left(\frac{2\eps^2 w}{R}\right),$
  \end{enumerate}
  where $w = \cost(\sol_1) + \cost(\sol_2)$ and
  $\log_+(z) = \max(0, \log z)$, $\log_+(0) = 0$.
\end{lemma}

The proof of~\Cref{lem:bipoint_merging_lem} proceeds by induction on
$|\sol_1| + |\sol_2|$. If there exists some ball in
$\sol_1 \cup \sol_2$ that does not contain any point of $X$, it can
simply be dropped. Thus we assume that each ball in
$\sol_1 \cup \sol_2$ contains at least one point from $X$. Let
$k_1 = |\sol_1|, k_2 = |\sol_2|$. If $k_1 = k_2$, the cheaper of the
two sets already satisfies all three requirements of the lemma
statement. By swapping $(\sol_1, \theta)$ and $(\sol_2, 1-\theta)$ if necessary, we may assume that $k_1 < k_2$. Let
$k = \theta k_1 + (1-\theta) k_2$ and
$F = \theta \cost(\sol_1) + (1-\theta) \cost(\sol_2)$. Note that
\[\theta = \frac{k_2 - k}{k_2 - k_1} \qquad \text{and} \qquad (1-\theta) = \frac{k - k_1}{k_2 - k_1}.\]
The first three base cases are particularly simple to handle:

\myparagraph{Base case 1: $k_1 = 0$ or $k_2 = 0$ or $|X| = 0$.} Here, we can simply return the empty set. (Also, if $\theta = 0$, we simply return $\sol_2$, which has $k_2 = k$ balls and cost $\cost(\sol_2) = F$.)

\myparagraph{Base case 2: $\cost(\sol_1) \leq F$.} Here, we can simply return $\sol_1$ since $|\sol_1| = k_1 \leq k$. Thus, we assume $\cost(\sol_2) \leq F \leq \cost(\sol_1)$ in the rest of the section.

\myparagraph{Base case 3: $(1-\theta) \leq \eps$.} In this case as well, we return $\sol_1$. Since $\theta \ge 1-\eps$, we have:
$\cost(\sol_1) \leq \frac{F}{\theta} \leq \frac{F}{1 - \eps} \le F(1 +
2 \eps).$

\subsubsection{Case 4: $\theta \leq \eps$}

In this fourth case, $\sol_2$ has only a few more balls than the
budget $k$. Assign each ball in $\sol_2$ to an arbitrary ball in
$\sol_1$ that it intersects (such a ball must exist since each ball
from $\sol_2$ contains at least one point in $X$, which in-turn must
be covered by $\sol_1$). Let $B_1, B_2, \ldots, B_{k_1}$ be the set of
balls in $\sol_1$. Say $s_i$ balls of $\sol_2$ are assigned to $B_i$,
and the maximum radius among these $s_i$ balls is $\hat{r}_i$ (assumed
to be $0$ if $s_i$ equals $0$). Note that
$B'_i = \Ball(c^{}_{B_i}, r^{}_{B_i} + 2\hat{r}_i)$ covers all the
$s_i$ balls assigned to $B_i$. Replacing all these $s_i$ balls in
$\sol_2$ by $B'_i$ reduces the number of balls by $s_i - 1$ (if
$s_i = 0$, the replacement increases the ball count by $1$). This
replacement adds a ball of radius $r^{}_{B_i} +2 \hat{r}_i$ and
removes balls whose total sum of radii is at least $\hat{r}_i$. Thus,
the increase in cost is at most $r^{}_{B_i} + \hat{r}_i$. We aim to
make a subset of these replacements, such that the total number of
balls gets reduced by at least $k_2 - k$ and the increase in cost is
minimized. Consider the following integer program, where $x_i$ is a
variable that indicates whether we make the $i^\text{th}$ replacement
or not.
\begin{align*}
    \text{minimize } & \sum_{i=1}^{k_1} (r^{}_{B_i} + \hat{r}_i) x_i \\
    \text{subject to } & \sum_{i=1}^{k_1} x_i (s_i - 1) \ge k_2 - k \\
    & x_i \in \{0, 1\}, \forall i \in [k_1].
\end{align*}

The above program is feasible since $x_i = 1$ for all $i$ is a feasible solution. Any set of replacements corresponding to a feasible solution results in a set of at most $k$ balls. Consider the fractional relaxation $0 \le x_i \le 1$ of the above integer program. Observe that $x_i = \theta$ for all $i \in [k_1]$ is a feasible solution of the fractional relaxation. Indeed,
\[\sum_{i = 1}^{k_1} \theta(s_i - 1) = \theta (k_2 - k_1) = k_2 - k.\]
The sum of $r_{B_i}$ over all $i$ equals $\cost(\sol_1)$ and the sum of $\hat{r}_i$ over all $i$ is at most $\cost(\sol_2)$ since each ball from $\sol_2$ is assigned to exactly one ball in $\sol_1$. The objective value of this fractional solution is therefore at most $\theta (\cost(\sol_1) + \cost(\sol_2))$. Thus, the optimum value of the fractional relaxation is at most $\theta (\cost(\sol_1) + \cost(\sol_2))$. Furthermore, any extreme point solution contains at most one fractional variable. We find an extreme point optimal solution $y$. By optimality of $y$, its objective value is at most $\theta (\cost(\sol_1) + \cost(\sol_2))$. If $y$ has a fractional variable $y_j \in (0, 1)$, we set $y_j$ to $1$ if $s_j \ge 1$, and to $0$ otherwise (if $y$ is already integral, we leave it unchanged). Note that this maintains feasibility and transforms $y$ into an integral solution with objective value at most $\theta (\cost(\sol_1) + \cost(\sol_2)) + r_{B_j} + \hat{r}_j \leq \theta(\cost(\sol_1) + \cost(\sol_2)) + 2R$. The set $\cS$ of balls obtained on making the replacements to $\sol_2$ corresponding to this integral solution satisfies
\begin{align*}
    \cost(\cS) &\leq \cost(\sol_2) + \theta(\cost(\sol_1) + \cost(\sol_2)) + 2R\\
    &= F + 2\theta \cost(\sol_2) + 2R\\
    &\leq F(1 + 2\eps) + 2R \leq F(1 + 2\eps) + \frac{R}{\eps^2}.
\end{align*}

\subsubsection{Case 5: $\theta \in [\eps,1-\eps]$}

The case where $\theta$ is not close to either zero or one is by far
the hardest case, and it is discussed in the rest of this section.
Our strategy will be to choose a set of balls to include in our
solution and use the induction hypothesis on the remaining
(sub)problem. We want the chosen set of balls to have a count less
than the reduction in $\theta k_1 + (1-\theta) k_2$, and cost less
than the reduction in
$\theta \cost(\sol_1) + (1-\theta) \cost(\sol_2)$. The following
lemma quantifies the notion of ``small'' and ``cheap''.
\begin{lemma}
\label{lem:small_and_cheap}
    Let $\theta \in [0,1]$. Consider a set $\cC$ of balls. Let $\sol_1'$ (resp. $\sol_2'$) be any subset of balls in $\sol_1$ (resp. $\sol_2$) that are fully covered by $\cC$, that is $B \subseteq \bigcup_{C \in \cC} C$ for all $B \in \sol_1' \cup \sol_2'$.
    Let $X'$ be the set of points in $X$ covered by $\cC$. Let \[\cS'' = \textsc{MergeSolutions}(X \setminus X', \sol_1 \setminus \sol_1', \sol_2 \setminus \sol_2', \theta) \quad \text{and} \quad \cS = \cC \cup \cS''.\]
    Suppose $\cS''$ satisfies all three conditions of~\Cref{lem:bipoint_merging_lem}. Then
    \begin{enumerate}[nosep]
        \item $\cS$ covers $X$.
        \item If $|\cC| \leq \min(|\sol_1'|, |\sol_2'|)$, the second condition of~\Cref{lem:bipoint_merging_lem} is satisfied by $\cS$.
        \item If $\cost(\cC) \leq \theta \cost(\sol_1') + (1-\theta) \cost(\sol_2')$, the third condition of~\Cref{lem:bipoint_merging_lem} is satisfied by $\cS$.
    \end{enumerate}
\end{lemma}
\begin{proof}
    Observe that both $\sol_1 \setminus \sol_1'$ and $\sol_2 \setminus \sol_2'$ cover $X \setminus X'$ since both $\sol_1', \sol_2'$ are covered by $\cC$, which does not contain any point in $X \setminus X'$. Since $\cS''$ satisfies all three conditions of~\Cref{lem:bipoint_merging_lem}, $\cS''$ covers $X \setminus X'$. Thus, $\cS$ covers $X$ as $\cC$ covers $X'$. Furthermore,
    \begin{equation}
    \label{eqn:ind_cnt}
        |\cS''| \leq \theta|\sol_1 \setminus \sol_1'| + (1-\theta)|\sol_2\setminus \sol_2'|,
    \end{equation}
    and
    \begin{equation}
        \label{eqn:ind_cost}
    \cost(\cS'') \leq (\theta \cost(\sol_1 \setminus \sol_1') + (1-\theta) \cost(\sol_2 \setminus \sol_2')) (1 + 2 \eps) + \frac{R}{\eps^2} + \frac{144R}{\eps^2}\log_+\left(\frac{2\eps^2 w}{R}\right).
    \end{equation}
    If $|\cC| \leq \min(|\sol_1'|, |\sol_2'|)$, then $|\cC| \leq \theta |\sol_1'| + (1-\theta) |\sol_2'|$. Substituting this into~\eqref{eqn:ind_cnt} and using $\cS = \cC \cup \cS''$ implies that the second condition of~\Cref{lem:bipoint_merging_lem} is met. Similarly, substituting $\cost(\cC) \leq \theta \cost(\sol_1') + (1-\theta) \cost(\sol_2')$ in~\eqref{eqn:ind_cost} and using $\cS = \cC \cup \cS''$ implies that the third condition of~\Cref{lem:bipoint_merging_lem} is met.
\end{proof}
If there exists some $B \in \sol_1 \cap \sol_2$, we can set $\cC = \sol_1' = \sol_2' = \{B\}$ in~\Cref{lem:small_and_cheap} and apply the induction hypothesis. Henceforth, we assume $\sol_1 \cap \sol_2 = \emptyset$.

We assign each point to an arbitrary ball in $\sol_1$ containing
it. We do the same for $\sol_2$. Formally, we find maps $\mu_1: X \to
\sol_1, \mu_2: X \to \sol_2$,  $x \in \mu_1(x) \cap \mu_2(x)$ for all
$x \in X$. Such mappings exist as both sets of balls individually
cover $X$.
We then define a bipartite graph $G$ with vertex set
$\sol_1 \cup \sol_2$ (dropping any ball $B \in \sol_\ell$ with
$\mu^{-1}_\ell(B) = \emptyset$, which is redundant for covering $X$). For each $x \in X$, we add the edge $(\mu_1(x),
\mu_2(x))$ to the graph. We find connected components in this graph.
Let there be $t$ connected components. We consider two cases:

\textbf{Case A: $t > 1$.} For the $i^\text{th}$ component, let the vertex set be $\sol_1^i \cup \sol_2^i$, where $\sol_1^i \subseteq \sol_1$ and $\sol_2^i \subseteq \sol_2$. Let $X_i = \bigcup_{B \in \sol_1^i}\mu_1^{-1}(B)$ be the set of points that map to $\sol_1^i$ under $\mu_1$. Note that $\bigcup_{B \in \sol_2^i}\mu_2^{-1}(B)$ also equals $X_i$. For any $x$ such that $\mu_1(x) \in \sol_1^i$ (resp. $\mu_2(x) \in \sol_2^i$),  $\sol_2^i$ (resp. $\sol_1^i$) must contain $\mu_2(x)$ (resp. $\mu_1(x)$) since $(\mu_1(x), \mu_2(x))$ is an edge. Note that $(X_1, X_2, \ldots, X_t)$ is a partition of $X$. For the $i^{\text{th}}$ component, let $a_i = |\sol_1^i|, b_i = |\sol_2^i|, u_i = \cost(\sol_1^i)$ and $v_i = \cost(\sol_2^i)$. Consider an initial set $\sol_2$ which contains $k_2$ balls and costs $\cost(\sol_2)$. We shall use $\sol_1^i$ instead of $\sol_2^i$ for some components. Let us introduce a variable $x_i$ to denote whether we make this replacement in the $i^\text{th}$ component. If this replacement is made, we use $a_i - b_i$ more balls (if $a_i < b_i$ then the replacement decreases the number of balls) and it costs $u_i - v_i$ more (if $u_i < v_i$, then the replacement reduces cost). We aim to make a subset of replacements such that the final number of balls is at most $k$. This motivates the following integer program.
\begin{align*}
    \text{minimize } & \cost(\sol_2) + \sum_{i=1}^{t} x_i (u_i - v_i) \\
    \text{subject to } & k_2 + \sum_{i=1}^{t} x_i (a_i - b_i) \le k\\
    & x_i \in \{0, 1\}, \forall i \in [t].
\end{align*}
This integer program is feasible since $x_i = 1$ for all $i \in [t]$ leads to a feasible solution with $k_1 \leq k$ balls. Consider the fractional relaxation $0 \leq x_i \leq 1$ of the above program. Again, $x_i = \theta$ for all $i$ is a fractional solution, since
\[k_2 + \sum_{i=1}^{t} \theta(a_i - b_i) = k_2 + \theta (k_1 - k_2) = k.\]

The cost of this fractional solution equals $\cost(\sol_2) + \theta( \cost(\sol_1) - \cost(\sol_2)) = F$. We now find an extreme-point optimal solution $y$. This has at most one fractional variable, say $y_f$ (if there is no fractional variable, we choose an arbitrary $f \in [t]$). Optimality of $y$ implies
\begin{equation}
    \label{eqn:y_opt}
\cost(\sol_2) + \sum_{i \in [t] \setminus \{f\}} y_i(u_i - v_i) + y_f(u_f - v_f) \leq F.
\end{equation}
Feasibility of $y$ implies
\begin{equation}
    \label{eqn:y_feas}
k_2 + \sum_{i \in [t]\setminus \{f\}} y_i(a_i - b_i) + y_f(a_f - b_f) \leq k.
\end{equation}

We initialize a set $\cS$ of balls as empty. For each $i \neq f$, if $y_i$ equals $0$, we add $\sol_2^i$ to $\cS$. Otherwise, $y_i$ must be $1$ and we include $\sol_1^i$ in $\cS$. As compared to $\sol_2^i$, we increase the count of balls by $a_i - b_i$ and cost by $u_i - v_i$ for each $i \in [t] \setminus \{f\}$ with $y_i = 1$. For the component $f$, we add the set $\cT$ of balls returned by the recursive call \textsc{MergeSolutions}$(X_f, \sol_1^f, \sol_2^f, y_f)$ to $\cS$. From the induction hypothesis, we get that $\cT$ covers $X_f$ and thus $\cS$ covers $X$ since for each other component $i \neq f$ we select either $\sol_1^i$ or $\sol_2^i$, both of which cover $X_i$. We can also bound the size of $\cT$ from the induction hypothesis as follows.
\begin{equation}
    \label{eqn:T_cnt}
|\cT| \leq y_f a_f + (1 - y_f) b_f = y_f(a_f - b_f) + b_f,
\end{equation}

The total number of balls in the final set $\cS$ satisfies
\begin{align*}
|\cS|&=k_2 - b_f + \sum_{i \in [t] \setminus \{f\}} y_i(a_i - b_i) + |\cT|\\ &\leq k_2 + \sum_{i \in [t] \setminus \{f\}}y_i(a_i - b_i) + y_f(a_f - b_f)\\
&\leq k,
\end{align*}
where the first inequality follows from~\eqref{eqn:T_cnt} and the second inequality follows from~\eqref{eqn:y_feas}. Now, we bound the cost of $\cT$ using the induction hypothesis (with component weight $w_f := u_f + v_f \leq w$) as follows.
\begin{equation}
    \label{eqn:T_cost}
    \begin{aligned}
\cost(\cT) &\leq (y_f u_f + (1 - y_f) v_f) (1 + 2\eps) + \frac{R}{\eps^2} + \frac{144R}{\eps^2} \log_+\left(\frac{2\eps^2 w_f}{R}\right)\\
&\leq (v_f + y_f (u_f - v_f)) (1 + 2\eps) + \frac{R}{\eps^2} + \frac{144R}{\eps^2} \log_+\left(\frac{2\eps^2 w}{R}\right).
    \end{aligned}
\end{equation}
The last two terms in the above equation match those in the cost bound required by the lemma statement. Let their sum be $Q$. The final set $\cS$ of balls satisfies
\begin{equation}
\label{eqn:cost_S_full}
\begin{aligned}
    \cost(\cS) &= \cost(\sol_2) - v_f + \sum_{i \in [t] \setminus \{f\}} y_i(u_i - v_i) + \cost(\cT)\\
    &\leq \cost(\sol_2) - v_f + \sum_{i \in [t] \setminus \{f\}} y_i(u_i - v_i) + (v_f + y_f (u_f - v_f)) (1 + 2\eps) + Q\\
    &\leq F + 2 \eps (v_f + y_f (u_f - v_f)) + Q\\
    &\leq F(1 + 2\eps) + Q,
\end{aligned}
\end{equation}
matching the required bound in the lemma statement. Here, the first inequality follows from~\eqref{eqn:T_cost}, the second inequality follows from~\eqref{eqn:y_opt} and the last inequality holds since $v_f + y_f(u_f - v_f) \leq F$ (since $\cost(\sol_2) = \sum_{i=1}^t v_i$,~\eqref{eqn:y_opt} rewrites as $\sum_{i=1}^t (v_i + y_i(u_i - v_i)) \leq F$, and every term $v_i + y_i(u_i - v_i) = y_i u_i + (1-y_i)v_i \geq 0$).

\textbf{Case B: $t = 1$.} For each ball $B$, let $\sol_1^B, \sol_2^B$
denote the set of balls from $\sol_1$ (resp. $\sol_2$) that intersect
$B$. If there exists a ``relevant'' ball $B \in \cB$ centered at a point $c_B \in X$ for which $r^{}_B + 2R \leq \theta \cost(\sol_1^B) + (1-\theta) \cost(\sol_2^B)$, we include $B' = \Ball(c^{}_B, r^{}_B + 2R)$ in our solution. Observe that the ball $B'$ covers all balls in $\sol_1^B \cup \sol_2^B$. Then, we make a recursive call \textsc{MergeSolutions}$(X \setminus B', \sol_1 \setminus \sol_1^B, \sol_2 \setminus \sol_2^B, \theta)$ to cover all remaining points. Note that $\sol_1^B$ (resp. $\sol_2^B$) is non-empty since there must be a ball in $\sol_1$ (resp. $\sol_2$) that covers $x$ and such a ball intersects $B$. Applying the induction hypothesis and using $\cC = \{B'\}, \sol_1' = \sol_1^B, \sol_2' = \sol_2^B$ in~\Cref{lem:small_and_cheap} suffices.

In the remaining part, we therefore assume that for any ball $B$
centered at a point in $X$, $\theta \cost(\sol_1^B) + (1-\theta)
\cost(\sol_2^B) < r^{}_B + 2R$ (note that this holds for arbitrary radius $r^{}_B \geq 0$, since shrinking $r^{}_B$ to the distance to the furthest point of $P$ in $B$ gives a canonical ball in $\cB$ covering the same points). For each such ball $B$, let $w^{}_B = \cost(\sol_1^B) + \cost(\sol_2^B)$ denote the sum of the radii of all the balls in both $\sol_1, \sol_2$ that intersect $B$. Since $\min(\theta, 1-\theta) \geq \eps$, we get

\begin{equation}
\label{eqn:sparse_balls}
    w^{}_B \leq \frac{r^{}_B + 2R}{\eps}.
\end{equation}

We will call $w = \cost(\sol_1) + \cost(\sol_2)$  the \emph{weight} of the problem, which we will treat as our progress measure. If $w \leq \frac{R}{\eps^2}$, we return $\sol_1$, since it costs at most $\frac{R}{\eps^2}$ and uses at most $k$ balls, trivially satisfying the requirements in the lemma statement. In order to make progress, our goal will be to reduce the weight by a factor of $1 - O(\eps)$. To do so, select an arbitrary point $x \in X$, and set $D = \tfrac{\eps\,w}{3}$. Let $B^{\lo} = \Ball(x, D)$ and $B^{\hi} = \Ball(x, 2D)$. From~\eqref{eqn:sparse_balls}, we have
\begin{equation}
    \label{eqn:outer}
w^{}_{B^{\hi}} \leq \frac{2\eps w/3 + 2R}{\eps} \leq \tfrac{9}{10}w,
\end{equation}
using $R \leq \eps^2 w$ and $\eps < 1/10$. This also gives $w^{}_{B^{\lo}} \leq \tfrac{9}{10}w$, since $B^{\lo} \subseteq B^{\hi}$. Thus, the sum of radii of all the balls that do not intersect (are fully outside) $B^{\lo}$ is at least $w/10 > 0$. Thus, there must be at least one ball $A \in \sol_1 \cup \sol_2$ that does not intersect $B^{\lo}$. There also must be a ball $B \in \sol_1$ that contains $x$. Since the graph $G$ is connected, there exists a simple path in $G$ from $B$ to $A$. Let $C$ be the first ball in the path that does not intersect $B^{\lo}$. Such a ball exists since $A$ does not intersect $B^{\lo}$. Let $C'$ be the ball preceding $C$ in the path. Since there exists an edge between $C'$ and $C$ in the graph, they contain a common point $x'\in X$. However, since $C$ does not intersect $B^{\lo}$, $x' \notin B^{\lo}$ and thus $d(x, x') > D$. Also from the triangle inequality, this distance must be at most twice the sum of radii of all the balls in the path up to $C'$. Thus, we get
\begin{equation}
    \label{eqn:inner}
w^{}_{B^{\lo}} > \frac{D}{2} = \frac{\eps w}{6}.
\end{equation}

Equations~\eqref{eqn:outer} and~\eqref{eqn:inner} imply that for any $\ell \in [D, 2D]$, balls of total weight at most $(1-\eps/6)w$ are fully inside $\Ball(x, \ell)$ and balls of total weight at most $(1-\eps/6)w$ are fully outside $\Ball(x, \ell)$ respectively. Furthermore, if $\ell \in [D, 2D]$ is chosen uniformly at random, then the probability that a ball $B \in \sol_1 \cup \sol_2$ is cut (has at least one point inside and one point outside) by $\Ball(x, \ell)$ is at most $\frac{2r^{}_B}{D}$. Thus, in expectation the total number of balls cut by $\Ball(x, \ell)$ is at most $\frac{2w}{D} = \frac{6}{\eps}$. Thus, there exists at least one $L \in [D, 2D]$ for which the number of cut balls from $\sol_1 \cup \sol_2$ is at most $\frac{6}{\eps}$. We find such an $L$ by iterating over all $O(n)$ relevant possibilities. From now on, let $B$ denote $\Ball(x, L)$. We call this the boundary ball.

Let $\cC$ be the set of balls cut by the boundary ball $B$. Note that
$\cC \neq \emptyset$: since $G$ is connected, $x \in B$ is covered by
a ball in $\sol_1$, and~\eqref{eqn:outer} guarantees at least one ball
in $\sol_1 \cup \sol_2$ is disjoint from $B^{\hi} \supseteq B$, any
path between them in $G$ must contain a ball cut by $B$. Let $\cC_1 =
\cC \cap \sol_1$ and $\cC_2 = \cC \cap \sol_2$. For each $C \in \cC$
that does not have a neighbor (from $G$) in $\cC$, add an arbitrary
neighbor of $C$ to $\cC$ (and $\cC_1$ or $\cC_2$ depending on which
set the neighbor belongs to). The size of $\cC$ is now at most
$\frac{12}{\eps}$, with $|\cC_1| \ge 1$ and $|\cC_2| \ge 1$. Now,
consider the connected components of the subgraph $G[\cC]$. For each
connected component of $G[\cC]$, we choose in our solution a ball
centered at the center of one of the balls in the component, and
radius equal to twice the sum of radii of all the balls in the
component. Let $\wh{\cC}$ denote this set of chosen covering
balls. Since each component contains at least one ball each from
$\cC_1$ and $\cC_2$, the total number of chosen balls is $|\wh{\cC}|
\leq$ at most $\min(|\cC_1|, |\cC_2|)$. Also, the sum of radii of all
the chosen balls is therefore $\cost(\wh{\cC})$ is at most $\frac{24}{\eps} R$, since $|\cC| \leq \frac{12}{\eps}$ and each ball in $\sol_1 \cup \sol_2$ has radius at most $R$. Let $X'$ denote the points covered by the chosen balls $\wh{\cC}$.

Now consider the remaining subproblem $(X \setminus X', \sol_1
\setminus \cC_1, \sol_2 \setminus \cC_2, \theta)$ after dropping any
balls that do not contain a point of $X \setminus X'$. Observe that
every remaining ball in $(\sol_1 \setminus \cC_1) \cup (\sol_2
\setminus \cC_2)$ lies either fully inside $B$ or fully outside $B$,
so in the bipartite intersection graph on $(\sol_1 \setminus \cC_1)
\cup (\sol_2 \setminus \cC_2)$, there are no edges between balls
inside $B$ and balls outside $B$. Consequently, every connected
component of this remaining graph lies either entirely inside $B$ or
entirely outside $B$, and therefore has weight at most
$(1-\eps/6)w$.

Applying the connected-component LP procedure of Case~1
to $(X \setminus X', \sol_1 \setminus \cC_1, \sol_2 \setminus \cC_2,
\theta)$ selects integral solutions for all components except at most
one fractional component $(X_f, \sol_1^f, \sol_2^f, y_f)$, which we
solve recursively via $\cT = \textsc{MergeSolutions}(X_f, \sol_1^f,
\sol_2^f, y_f)$ (note $|\sol_1^f| + |\sol_2^f| \leq |\sol_1| +
|\sol_2| - 2$ since $|\cC_1|, |\cC_2| \geq 1$). Since $|\wh{\cC}| \leq
\min(|\cC_1|, |\cC_2|) \leq \theta |\cC_1| + (1-\theta)|\cC_2|$, the
total number of balls in the combined solution $\cS$ is at most
$\theta |\sol_1| + (1-\theta)|\sol_2|$. For the cost, since component
$f$ has weight $w_f \leq (1-\eps/6)w$ and $w > R/\eps^2$, we have
\[
  \log_+\left(\frac{2\eps^2 w}{R}\right) - \log_+\left(\frac{2\eps^2 w_f}{R}\right) \geq \min\left(\log 2,\, \log\frac{1}{1-\eps/6}\right) \geq \frac{\eps}{6},
\]
where we used $\log(1/(1-y)) \geq y$ for $y \in (0,1)$ and $\eps <
1/10$. Therefore, in~\eqref{eqn:cost_S_full}, the reduction in the
logarithmic term is at least $\frac{\eps}{6} \cdot \frac{144R}{\eps^2}
= \frac{24R}{\eps} \geq \cost(\wh{\cC})$, which pays for the boundary
balls $\wh{\cC}$ and establishes the cost bound
of~\Cref{lem:bipoint_merging_lem}.

The runtime of the algorithm is polynomial in $n$ and $k_1 + k_2$, since we make at most $O(k_1 + k_2)$ recursive calls, and each call takes polynomial time. This completes the proof of~\Cref{lem:bipoint_merging_lem}. The following argument removes the logarithmic term in the cost bound at the expense of an $O(F\eps + R/\eps^3)$ additive term, proving~\Cref{thm:merging_thm}.

\begin{proof}[Proof of~\Cref{thm:merging_thm}]
  If $\theta \not\in (\eps,1-\eps)$ (base cases 3 \& 4), the
  returned solution has cost at most $F(1 +2\eps) + 2R$ and the theorem follows. Else,
  $F = \theta \cost(\sol_1) + (1-\theta) \cost(\sol_2) \geq \eps
  w$. Substituting this in the cost bound
  of~\Cref{lem:bipoint_merging_lem} gives
  \[\cost(\cS) \leq F(1 + 2\eps) + \frac{R}{\eps^2} +
    \frac{144R}{\eps^2}\log_+\left(\frac{2\eps F}{R}\right).\] Using
  the inequality $\log_+(uv) \leq u + \log_+(v)$ for
  $u = \frac{\eps^3 F}{R} > 0$ and $v = \frac{2}{\eps^2} \geq 1$, we
  immediately obtain
  \[
    \cost(\cS) \leq F(1 + 2\eps) + \frac{R}{\eps^2} +
    \frac{144R}{\eps^2}\left(\frac{\eps^3 F}{R} +
      \log\frac{2}{\eps^2}\right) = F(1 + 146\eps) +
    \frac{R}{\eps^2}\left(1 + 144\log\frac{2}{\eps^2}\right),
  \]
  which is at most $(1 + O(\eps))F + O(R/\eps^3)$, completing the
  proof of~\Cref{thm:merging_thm}.
\end{proof}

\section*{AI Acknowledgment}
An initial PTAS for the problem was obtained by GPT-6 Astra; we
initially prompted the model to give a better-than-3 approximation,
then better-than-2, and finally a PTAS. The authors then worked on
understanding and simplifying the proposed approach, significantly
more complicated than the presented solution, in collaboration with
GPT Astra and Opus 5. The final proofs have been written by the
authors completely from scratch. ChatGPT, Claude and Gemini were then
used to review proofs, identify typos and helping with some rephrasing.

The three main simplifications made by the authors are: (a) our use of
the random graph partitioning approach, observing that the expected number of extra copies can be bounded by $O(\eps)$ in expectation, instead of the use of a proximity-graph with small treewidth initially proposed by Astra,
(b) our handling of small balls seamlessly instead of the use of
``atoms'' which added complexity to the process, and (c) our use of
radius-restricted LP-based checks to achieve local sparsity in the radius-bounded case,
instead of the longer and more complicated proposed approach.

\appendix

\newpage

\section{Deferred proofs from the LMP approximation scheme}
\GraphPartition*
\begin{proof}
    For a vertex $u$, let $\delta(u) = d_H(u, C)$. Since $C$ is a clique, $d_H(u, c) \leq \delta(u) + 1$ for each $c \in C$. Let $u_1, \ldots, u_m$ be the vertices with $\delta(u) \leq 2U$, ordered so that $\delta(u_1) \leq \cdots \leq \delta(u_m)$.

    Fix $D$ and let $w$ be the first vertex in the permutation with $\delta(w) \leq D$. Every earlier vertex has distance $> D$ from all of $C$. Thus, if all of $C$ is within distance $D$ of $w$, then all vertices of $C$ end up in the group of $w$. Otherwise, some vertex of $C$ has distance $> D$ from $w$, which gives $\delta(w) \leq D < \delta(w) + 1$, that is, $D = \delta(w)$.

    Hence, if $C$ is split, then there is some $j$ such that $D = \delta(u_j)$ and $u_j$ comes first in the permutation among all vertices with $\delta(u) \leq D$. These vertices include $u_1, \ldots, u_j$, so for any fixed $D$, the latter event has probability at most $1/j$, as the permutation is independent of $D$. Also, $\Pr[D = \delta(u_j)] \leq 1/U$. By a union bound, the probability that $C$ is split is at most
    \[\sum_{j=1}^{m} \frac{1}{U} \cdot \frac{1}{j} \leq \frac{\log m + 1}{U}. \qedhere\]
\end{proof}
\section{Deferred proofs from the bounded-radii LMP scheme}
\label{sec:app-lmp-bounded}

In this section, we prove~\Cref{lem:dp_bounded} analogous to~\Cref{thm:lmp_scheme}. We assume that $P'' \neq \emptyset$, since otherwise $\cS_{\mathrm{dp}} = \emptyset$ suffices. Since each ball of $\cO^{3R}$ has radius at most $a_t$,~\Cref{lem:radii_far_from_thresholds} continues to hold for these balls.

\paragraph{Partitions.} The proofs of~\Cref{lem:far_part_far},~\Cref{clm:par_misses_far_part},~\Cref{clm:partial_doesnt_intersect_or_full_covers} and~\Cref{clm:active_implies_significant} use only that the optimal balls are certified and the triangle inequality, and so they continue to hold by~\Cref{clm:certified_bounded}\ref{certified:contains_opt}.

\paragraph{Sparsity bounds.} Apart from~\Cref{lem:num_close_net_points_small}, which is replaced by~\Cref{lem:num_close_bounded}, the optimality of $\OPTlambda$ is used only in~\Cref{clm:num_intersections_opt}. We replace it by the following claim.

\begin{claim}
\label{clm:num_intersections_bounded}
Fix $p \in P$, a level $i$ and $\rho \geq 0$ such that $\rho + 4a_i \leq r_{\max} - 2R$. The number of balls $B \in \cO^{3R}$ with $r^{}_B \in (a_{i-1}, a_i]$ whose partial expansions intersect $\Ball(p, \rho)$ is at most $\frac{6(\rho + 4a_i + \lambda)}{a_{i-1} + \lambda}$.
\end{claim}
\begin{proof}
    As in~\Cref{clm:num_intersections_opt}, all these balls are contained in $\Ball(p, \rho + 4a_i)$ and each of them costs at least $a_{i-1} + \lambda$. The bound follows from~\Cref{lem:local_sparsity}.
\end{proof}

\paragraph{Updated constants.} We repeatedly use $\lambda \leq a_i$ and $a_i/(a_{i-1} + \lambda) \leq 2^L$. The analysis of the dynamic program then changes as follows.
\begin{itemize}
    \item In~\Cref{lem:num_copies}, we take $\rho = r^{}_B + 9a_i \leq 11a_i$. The number of significant net points within distance $\rho$ of $c^{}_B$ is at most $\frac{18(15a_i + \lambda)}{a_{i-1} + \lambda}$, and so the expected number of significant parts of $\cP_i$ that intersect $B$ is at most
    \[1 + \frac{36(15a_i + \lambda)}{a_{i-1} + \lambda} \cdot \frac{r^{}_B}{a_i} \leq 1 + 576 \frac{r^{}_B}{a_{i-1} + \lambda}.\]
    \item In~\Cref{lem:dist_leq_U_in_H}, we take $\rho = 22(2U + 1)a_i$, and the bound becomes
    \[|Y| \leq \frac{18(22(2U + 1)a_i + 4a_i + \lambda)}{a_{i-1} + \lambda} \leq 810 U \cdot 2^L.\]
    \item In~\Cref{lem:num_groups}, using the above and $\lo^{}_B \leq
      r^{}_B$, and letting $R_{\text{act}}$ denote the number of
      active children intersecting $B^{\text{par}}$,
      we get  $\EE[R_{\text{act}}] \leq 1 + 576 \frac{r^{}_B + 11\lo^{}_B}{a_{i-1} + \lambda} \leq 1 + 6912 \min(2^L, \frac{r^{}_B}{\lambda})$. By~\Cref{lem:clique_cut_prob} and the bound above, the clique $C$ is cut with probability at most $\frac{\log(810 U \cdot 2^L) + 1}{U} \leq \frac{4L + 11}{2^{3L}}$. Thus, the expected number of groups is at most
    \[1 + 6912 \cdot 2^L \min\left(1, \frac{r^{}_B}{\lambda}\right) \frac{4L + 11}{2^{3L}} \leq 1 + \frac{1}{2^L} \min\left(1, \frac{r^{}_B}{\lambda}\right),\]
    so the statement of~\Cref{lem:num_groups} is unchanged.
    \item In~\Cref{lem:benchmark_sets_small}, we take $\rho = 9a_i$ for the first bound and $\rho = 2U \cdot 22a_i + 9a_i$ for the second. Then,~\Cref{clm:num_intersections_bounded} gives
    \[|\cS_{X, i}| \leq \frac{6(13a_i + \lambda)}{a_{i-1} + \lambda} \leq 84 \cdot 2^L = K, \qquad |\cS_G| \leq \frac{6((44U + 13)a_i + \lambda)}{a_{i-1} + \lambda} \leq 300 U \cdot 2^L = M.\]
    With these values of $K$ and $M$,~\Cref{lem:dp_beats_benchmark} holds as stated.
    \item In~\Cref{lem:num_copies_benchmark}, we now have
    \[\EE[T_u] \leq 1 + 576 \frac{r^{}_B + 11\lo^{}_B}{a_{u-1} + \lambda} \leq \exp\left(6912 \frac{r^{}_B}{a_{u-1}}\right).\]
    The expected number of relevant nodes is therefore at most $\exp(6960\, r^{}_B / \hi^{}_B)$, and the expected number of copies of $B$ in the benchmark is at most
    \[1 + e^{6961} \frac{r^{}_B}{\hi^{}_B} + \frac{1}{2^L} \min\left(1, \frac{r^{}_B}{\lambda}\right).\]
\end{itemize}
In all of the above, the largest value of $\rho + 4a_i$ is $22(2U +
1)a_i + 4a_i \leq 45 U a_i \leq 135 U 2^L R \leq r_{\max} - 2R$
by~\eqref{eqn:a_t_bound}, and so~\Cref{lem:num_close_bounded}
and~\Cref{clm:num_intersections_bounded} apply.

\paragraph{The expected weight.} We have the following analog of~\Cref{lem:expected_weight}.
\begin{lemma}
\label{lem:expected_weight_bounded}
    Let $\cO = \cO^{3R}$, and let $\cO'$ be the benchmark constructed from $\cO$. Then,
    \[\EE[w(\cO')] \leq \cost(\cO)\left(1 - \frac{\eps}{2}\right) + \lambda |\cO|.\]
\end{lemma}
\begin{proof}
    The proof of~\Cref{lem:expected_weight} carries over, with $e^{6961}$ in place of $e^{1161}$. We have $\EE[\lo^{}_B/r^{}_B], \EE[r^{}_B/\hi^{}_B] \leq 2/L$ by~\Cref{lem:radii_far_from_thresholds}, and $L = \lceil e^{7100}/\eps \rceil$ gives $e^{6962}/L \leq e^{-138}\eps$. Hence, the excess from the additional copies of a ball $B$ with $r^{}_B > 0$ is at most $\frac{2}{5} \eps\, r^{}_B$ in expectation, and the contribution of $B$ is at most $r^{}_B(1 - \eps/2) + \lambda$. The argument for zero-radius balls is unchanged: since $\cO$ covers $P''$ and the leaves partition $P''$, a zero-radius ball is added to $\cO'$ at most once, and only if it belongs to $\cO$.
\end{proof}

We are now ready to prove~\Cref{lem:dp_bounded}.
\LMPBoundedDP*
\begin{proof}
    Let $\cO = \cO^{3R}$, let $\cF = \cD[(P'', t), \emptyset]$ and let $\cS_{\mathrm{dp}} = \{B^{\mathrm{full}}: B \in \cF\}$. By~\Cref{lem:dp_beats_benchmark}, $\cS_{\mathrm{dp}}$ covers $P''$. Each ball $B \in \cF$ has $r^{}_B \leq a_t$, and so $B^{\mathrm{full}}$ has radius at most $2\hi^{}_B \leq 2a_t \leq 6 \cdot 2^L R \leq r_{\max}$ by~\eqref{eqn:a_t_bound}.

    If $\cost(\cO) = 0$, then $\cost_\lambda(\cO) = \lambda |P''|$, and as in the proof of~\Cref{thm:lmp_scheme}, we have $w(\cF) \leq \cost_\lambda(\cO)$. Otherwise, $\cost(\cO) \geq 1$ since distances are integers, and~\Cref{lem:dp_beats_benchmark} and~\Cref{lem:expected_weight_bounded} give
    \[\EE[w(\cF)] \leq \EE[w(\cO')] \leq \cost_\lambda(\cO) - \frac{\eps}{2}.\]
    Also, $0 < \cost_\lambda(\cO) \leq \lambda n \leq \frac{10kn}{\eps}$, as opening a ball of radius $0$ at each point of $P''$ is feasible. By Markov's inequality,
    \[\Pr[w(\cF) > \cost_\lambda(\cO)] \leq \frac{\cost_\lambda(\cO) - \eps/2}{\cost_\lambda(\cO)} \leq 1 - \frac{\eps^2}{20kn}.\]
    We repeat the construction of $\cT$ and the dynamic program $O(\frac{n^2}{\eps^2} \log (n/\eps))$ times independently, and keep the solution $\cF$ of smallest weight. Then, $w(\cF) \leq \cost_\lambda(\cO)$ with probability at least $1 - \frac{\eps^2}{n^4}$, and in this case the lemma follows since $\frac{\cost(\cS_{\mathrm{dp}})}{1 + \eps} + \lambda |\cS_{\mathrm{dp}}| \leq w(\cF)$. The dynamic program takes time $n^{O(M)} = n^{2^{O(1/\eps)}}$ as before.
\end{proof}

\section{Deferred Proofs from the Bi-point Section}
\label{sec:app-BP}

\subsection{Finding the Bi-point Solution}

Recall the theorem about finding a good bi-point solution from the LMP
algorithm.

\FindBipoint*

To prove this, we begin with guessing the set $\sol_0$ of the largest
$k_0 = \min(k, c_{\max}\lceil\frac{1}{\eps^4}\rceil)$ balls of $\OPT$ by
iterating over $|\cB|^{k_0} \leq n^{2 c_{\max}\lceil\frac{1}{\eps^4}\rceil}$
possibilities. If $k_0 = k$, then we obtain the exact solution. Else,
let $P'$ be the set of points not covered by the $k_0$ largest optimal
balls and let $\OPT'$ denote the remaining set of optimal balls. Let
$k' = k - k_0$ be the remaining number of optimal balls. Note that
each ball in $\OPT'$ has radius at most $R_0:= \min_{B \in \sol_0} r^{}_B$. Notice that $R_0$ is known from the guessed set $\sol_0$, and since $\sol_0$ contains the $k_0 = c_{\max} \lceil 1/\eps^4 \rceil$ largest balls of $\OPT$, we have $R_0 \leq \frac{\cost(\sol_0)}{k_0} \leq \frac{\eps^4}{c_{\max}} \opt$. Since zero cost solutions can be found trivially
when they exist, we assume $\cost(\OPT') > 0$. In particular, we
assume $|P'| > k'$.

Set $\eta = \frac{\eps}{k'}, m = \lceil\frac{9k k'}{\eps^2}\rceil$ and let $\lambda_i = \eta \cdot i$ for each $i = 0, 1, \ldots, m$. For each $\lambda \ge 0$, let $\OPT^{R_0}_\lambda$ denote the cheapest set of balls that cover $P'$ under the constraint that each ball has radius at most $R_0$, and opening cost $\lambda$. Since $\OPT'$ is a candidate set of balls, we have that for each $\lambda \ge 0$:
\begin{equation}
\label{eqn:optimality_lambda}
\cost_\lambda(\OPT^{R_0}_\lambda) \le \cost_\lambda(\OPT').
\end{equation}

Let $\sol(\lambda_i)$ denote the output of the LMP approximation scheme (from~\Cref{thm:lmp_scheme_bndd_radii}) for $\lambda = \lambda_i$.
Each ball in $\sol(\lambda_i)$ has radius at most $R \leq  c_{\max} R_0 \leq \eps^4
  \opt$. From~\Cref{thm:lmp_scheme_bndd_radii} and~\eqref{eqn:optimality_lambda}, by taking a union bound over $i = \{0, 1, \ldots, m\}$ for the true optimal guess $\sol_0$ (which fails with probability at most $(m + 1)\eps^2/n^4 = O(1/n^2))$, we have with high probability for
  all $i = 0, 1, \ldots, m$:
\begin{equation}
\label{eqn:lmp_eps_i}
\frac{\cost(\sol(\lambda_i))}{1 + \varepsilon} + \lambda_i |\sol(\lambda_i)| \leq \cost_{\lambda_i}(\OPT').
\end{equation}

For $i = 0$, the opening cost is $0$ and hence the optimal solution is to open a ball of radius $0$ at each point. We replace $\sol(\lambda_0)$ by this solution to get $|\sol(\lambda_0)| = |P'| > k'$. For $i = m$, the opening cost $\lambda_m$ satisfies $\lambda_m \geq \frac{9k}{\eps}$, but $\cost(\OPT')$ is at most $\frac{8k}{\eps}$  (from~\Cref{lem:reduction:radii}). From~\eqref{eqn:lmp_eps_i}, we get
\[\frac{\cost(\sol(\lambda_m))}{1 + \varepsilon} + \lambda_m |\sol(\lambda_m)| \leq \cost(\OPT') + \lambda_m |\OPT'| \leq \frac{8k}{\eps} + \lambda_m k'.\]

Rearranging, for the true guess we get $|\sol(\lambda_m)| - k' \leq
\frac{8k}{\eps \lambda_m} < 1$, implying $|\sol(\lambda_m)| \le k'$;
any candidate guess $\sol_0$ for which $|\sol(\lambda_m)| > k'$ is
simply discarded. Since $|\sol(\lambda_0)| > k'$ and $|\sol(\lambda_m)| \le k'$, there exists an index $j$ such that $|\sol(\lambda_j)| > k'$ and $|\sol(\lambda_{j+1})| \le k'$. Let $\lambda^1 = \lambda_{j+1}, \lambda^2 = \lambda_j$, $\cS^1 = \sol(\lambda_{j+1})$, $\cS^2 = \sol(\lambda_j)$ and $k_1 = |\cS^1|$, $k_2 = |\cS^2|$.

Since $m$ is polynomially bounded and computing each LMP approximation takes polynomial time for any fixed $\eps > 0$, it takes polynomial time to obtain these bi-point solutions $(\cS^1, \cS^2)$.

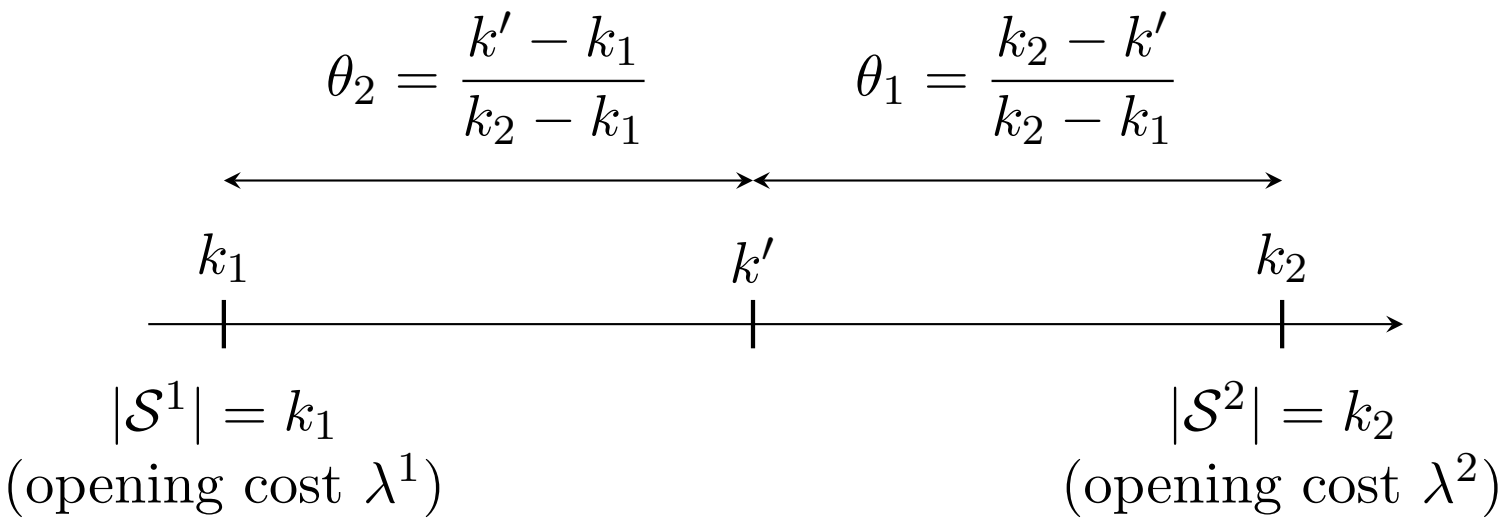
\begin{figure}[t]
    \centering
    \begin{tikzpicture}[>=stealth]
        \draw[->] (-0.5,0) -- (7.8,0);
        \draw[thick] (0,-0.16) -- (0,0.16);
        \draw[thick] (3.5,-0.16) -- (3.5,0.16);
        \draw[thick] (7,-0.16) -- (7,0.16);
        \node[above=4pt] at (0,0) {$k_1$};
        \node[above=4pt] at (3.5,0) {$k'$};
        \node[above=4pt] at (7,0) {$k_2$};
        \draw[<->] (0,0.95) -- node[above=3pt] {$\theta_2=\dfrac{k'-k_1}{k_2-k_1}$} (3.5,0.95);
        \draw[<->] (3.5,0.95) -- node[above=3pt] {$\theta_1=\dfrac{k_2-k'}{k_2-k_1}$} (7,0.95);
        \node[below=7pt,align=center] at (0,0) {$|\cS^1|=k_1$\\ (opening cost $\lambda^1$)};
        \node[below=7pt,align=center] at (7,0) {$|\cS^2|=k_2$\\ (opening cost $\lambda^2$)};
    \end{tikzpicture}
    \caption{The bi-point cardinalities and their convex-combination coefficients. Note that $\lambda^1 = \lambda^2 + \eta$.}
    \label{fig:bipoint-cardinalities}
\end{figure}

Define parameters $\theta_1 = \frac{k_2 - k'}{k_2 - k_1}$ and $\theta_2 = \frac{k' - k_1}{k_2 - k_1}$ to be such that $\theta_1 + \theta_2 = 1$ and $\theta_1\,k_1 + \theta_2\,k_2 = k'$. Let $F = \theta_1 \cost(\cS^1) + \theta_2 \cost(\cS^2)$.~\Cref{fig:bipoint-cardinalities} illustrates the bi-point cardinalities and their convex-combination coefficients. We claim that $F$ serves as a $(1 + O(\eps))$ approximation to $\cost(\OPT')$.

\begin{claim}
\label{clm:F_good_benchmark}
    $F \leq (1 + O(\eps)) \cost(\OPT')$.
\end{claim}
\begin{proof}
    From~\eqref{eqn:lmp_eps_i}, we get
    \[\frac{\cost(\cS^1)}{1 + \eps} + \lambda^1 |\cS^1| \leq \cost(\OPT') + \lambda^1|\OPT'|,\]
    and
    \[\frac{\cost(\cS^2)}{1 + \eps} + \lambda^2|\cS^2| \leq \cost(\OPT') + \lambda^2|\OPT'|.\]
    Adding $\theta_1$ times the first inequality and $\theta_2$ times the second inequality, and using $|\OPT'| \leq k'$, $\lambda^1 = \lambda^2 + \eta, \theta_1 \cost(\cS^1) + \theta_2 \cost(\cS^2) = F, \theta_1 + \theta_2 = 1$ gives:
    \[\frac{F}{1 + \eps} + \lambda^2 k' + \eta \theta_1 |\cS^1| \leq \cost(\OPT') + \lambda^2 k' + \eta \theta_1 k'.\]
    Canceling out $\lambda^2 k'$ gives
    \[\frac{F}{1 + \eps} \leq \cost(\OPT') + \eta \theta_1 (k' - |\cS^1|).\]
    Substituting $\eta = \frac{\eps}{k'}$ and using $\cost(\OPT') > 0$ (and hence $\geq 1$ since distances are integers) along with $0 < \eps < \frac{1}{10}$, we get the desired result.
\end{proof}

Setting $\sol_1 = \cS^1, \sol_2 = \cS^2$, and $\theta = \theta_1$ gives the bipoint solution $\sol_{bp} = (\sol_1, \sol_2, \theta)$ of size $k'$ and cost $\cost(\sol_{bp}) = F \leq (1 + O(\eps))\cost(\OPT')$, proving~\Cref{thm:find-BP}.
Thus, we can use~\Cref{thm:merging_thm} to merge $\cS^1$ and $\cS^2$ into a single solution and adding the guessed balls $\sol_0$, we get a solution $\cS$ satisfying $|\cS| \le k$ and
\[\cost(\cS) \leq \cost(\sol_0) + F(1 + O(\eps)) + O\left(\frac{R}{\eps^3}\right) \leq \opt(1 + O(\eps)),\]
where we use $F \leq \cost(\OPT')(1 + O(\eps))$ from~\Cref{clm:F_good_benchmark}, $\cost(\sol_0) + \cost(\OPT') = \opt$ and $R \leq \eps^4 \opt$.

{\small
\bibliography{references}
}

\end{document}